\documentclass[11pt]{article}
\usepackage{iclr2027_conference,times}
\usepackage{microtype}
\usepackage{amsmath,amssymb}
\usepackage{graphicx}
\usepackage{natbib}   
\usepackage{comment}

\usepackage{hyperref}
\usepackage{url}
\usepackage{booktabs}
\usepackage{makecell}
\usepackage{graphicx}
\usepackage{amsmath}
\usepackage{amssymb}
\usepackage{float}
\usepackage{multirow}
\usepackage{tikz}
\usepackage{booktabs,graphicx,threeparttable}
\usepackage[table]{xcolor}
\usepackage{xcolor}
\usepackage{tabularx}
\usepackage{array}
\definecolor{loopedhighlight}{RGB}{230,244,234}
\definecolor{ablationblue}{RGB}{0,0,0}
\usepackage{xcolor}

\title{\centering Looped Virtual Cell}

\author{%
  \parbox[t]{\dimexpr\textwidth-2\tabcolsep\relax}{%
    \centering\small\bfseries
    Chloe Wang\thanks{Equal contribution.},\enspace
    Xingyu Chen\footnotemark[1],\enspace
    Adam J. Litterman,\enspace
    Neal G. Ravindra\\
    Benjamin Herken,\enspace
    Ann C. Huang,\enspace
    Xinyue Rui,\enspace
    Haotian Cui,\enspace
    Ci Chu,\enspace
    Bo Wang\thanks{Correspondence to \texttt{bo.wang@xaira.com}}\\
    \mdseries
    Xaira Therapeutics, South San Francisco, CA, USA
  }%
}
\iclrfinalcopy
\newcommand{\ablationnew}[1]{#1}

\begin{document}
\maketitle
\fancyhead[L]{}
\begin{abstract}

Virtual cell perturbation models often collapse a dynamic cellular response into a static endpoint expression profile. We introduce \textbf{Looped Virtual Cell}, instantiated as \textbf{Looped X-Cell}, which turns endpoint prediction into a learned recurrent rollout over genes. Rather than predict all genes in one pass, Looped X-Cell repeatedly ranks unresolved genes, commits selected expression values, carries the partial endpoint state forward, and uses lookahead supervision so stages preview genes that will be committed shortly afterward. A scorer-latent outer loop can then revisit the staged rollout through recurrent latent state without directly feeding predicted expression values back into the input. Across four Replogle-Nadig cellular contexts, Looped X-Cell improves endpoint prediction over a fine-tuned X-Cell model, scGPT, {scDFM,} and a linear baseline under matched held-out perturbation splits. 
The learned ranks recover Reactome pathways across Th17, Replogle–Nadig, and Marson. Perturbations with similar rollout ranks also tend to target members of the same CORUM protein complex. Component ablations identify staged global ranking and lookahead supervision as the main drivers of HepG2 endpoint gains, while compute sweeps show that inner-loop resolution improves prediction more consistently than outer-loop recurrence. Together, these results show that learned gene rollout is a structured compute axis for virtual-cell endpoint models and an auditable internal trace for perturbation biology.

\end{abstract}

\section{Introduction}

Virtual cell perturbation models aim to predict how a cell responds to a genetic or chemical perturbation \citep{bunne2024build}. When a perturbation is introduced, its effects propagate through regulatory programs and signaling cascades that result in downstream expression changes \citep{dixit2016perturb,replogle2022mapping}. By the time an endpoint profile is measured, much of that intermediate structure is no longer observed directly.

Although the underlying response is dynamic, most current models are trained and evaluated as static endpoint predictors: given a control cell state and a perturbation, they predict the final perturbed expression profile \citep{lotfollahi2023predicting,hetzel2022predicting,roohani2024predicting,cui2024scgpt,adduri2026state,dong2026stack,wang2026xcell}. This endpoint formulation supports in silico prediction and experimental prioritization, where a generalizing model can predict and rank unmeasured perturbations in new cellular contexts before they are tested experimentally \citep{roohani2025biodiscoveryagent,rubbi2026many,bereket2026current}. However, it collapses a dynamic process into a single prediction.

This motivates \textbf{Looped Virtual Cell}, a framework for turning endpoint prediction into an ordered recurrent computation. We instantiate this idea on top of \textbf{X-Cell} \citep{wang2026xcell}, an endpoint perturbation model that predicts gene-expression responses from a control cell state and perturbation priors, yielding \textbf{Looped X-Cell}. Instead of predicting the endpoint profile in one shot, the model learns an order in which to resolve genes. Looped X-Cell scores unresolved genes, commits a subset of their predicted expression values, and carries those commitments forward before scoring the remaining genes again. Repeating this rank-and-commit process across inner-loop stages induces a learned rollout trajectory through the endpoint prediction. An outer loop then revisits the completed rollout through recurrent scorer state to refine the ordering over additional passes. The resulting ranks and stages expose an inspectable internal trace that can be tested against external pathway and protein-complex annotations. Our main contributions are:
\begin{itemize}
    \item \textbf{A looped modeling framework that exposes virtual cell computation through gene rollout.}
    Looped X-Cell explicitly models endpoint prediction as a recurrent rank-and-commit rollout over genes, exposing internal ranks and stages while improving endpoint prediction consistently across four Replogle-Nadig contexts \citep{replogle2022mapping,nadig2025transcriptome}.
    \item \textbf{Inspectable traces that recover biological structure without explicit supervision.}
    The learned rollout recovers context-specific pathways \citep{ragueneau2026reactome} and protein-complex structure \citep{steinkamp2025corum} in Replogle-Nadig, Th17 UPR, and genome-wide Marson cross-donor predictions \citep{zhu2025genome}.
    \item \textbf{New looped compute axes for perturbation prediction.}
    By varying inner-loop rollout resolution and outer-loop recurrent depth, we probe how the amount and granularity of internal computation affect endpoint prediction and learned biological structure.
\end{itemize}

\section{Method}
\subsection{Endpoint Prediction and the X-Cell Pre-trained Model}

Given a control-cell gene expression profile $x_c \in \mathbb{R}^{G}$ and a perturbation $p$, the goal is to predict the perturbed endpoint expression profile $x^\star \in \mathbb{R}^{G}$. Standard endpoint models learn a direct map $\hat{x}=f_\theta(x_c,p)$. X-Cell \citep{wang2026xcell} is one such endpoint perturbation model: it represents each gene with gene-identity and continuous expression-value encoders, injects perturbation information through cross-attention to perturbation-prior tokens, and decodes endpoint expression for all genes. {At inference time, X-Cell iteratively refines endpoint predictions by revealing predicted expression values for subsets of genes, but the reveal schedule is random and independent of the perturbation condition (Appendix~\ref{app:x-cell}).}

Looped X-Cell keeps the X-Cell tokenization, perturbation-prior conditioning, endpoint decoder, and fine-tuning losses {(Appendix~\ref{app:x-cell} and \ref{app:model_losses}), but learns the order in which to commit gene expression values.} At each stage, the model scores unresolved genes, selects a subset to resolve, predicts and commits their expression values, and conditions the next stage on the accumulated commitments. The final committed state is supervised by the measured endpoint expression, while a lookahead loss trains each stage to preview near-future genes before they are committed. Thus, Looped X-Cell learns a rollout order from endpoint and lookahead supervision without observed response trajectories or ground-truth order labels.

\subsection{Looped X-Cell Overview}
\label{sec:overview}

\begin{figure}[H]
    \centering
    \includegraphics[
        width=1.0\linewidth,
        trim=0 8.5in 0 0,
        clip
    ]{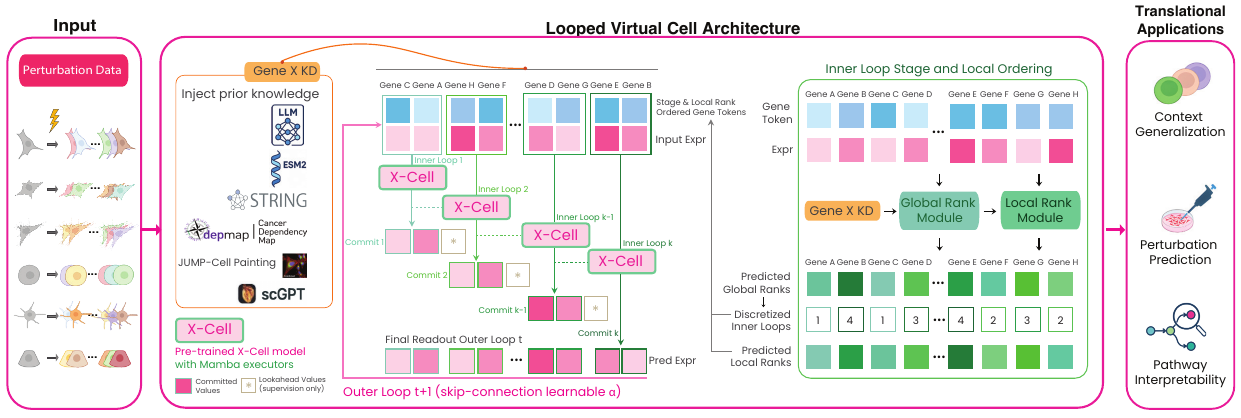}
    \caption{\textbf{Looped Virtual Cell overview.} Looped X-Cell predicts perturbation responses with two looped compute axes. The inner-loop staged rollout learns a global gene order, selects commit sets, and builds the endpoint stage by stage. Within each stage, a local scorer and Mamba executor process the selected genes sequentially and carry state across stages. The outer-loop recurrent pass repeats the staged rollout through scorer-latent recurrence and reads out the endpoint on the final pass. The resulting stage, global-rank, and local-rank views provide analysis features for probing the learned rollout.}
    \label{fig:method_overview}
\end{figure}

As illustrated in Figure~\ref{fig:method_overview}, Looped X-Cell introduces two looped compute axes. The \textbf{inner loop} constructs an endpoint prediction over $K$ rank-and-commit stages. At each stage, a global scorer ranks unresolved genes and selects the current commit set together with a near-future lookahead bucket. A local scorer orders these genes for a Mamba executor \citep{lahoti2026mamba} placed around the X-Cell cross-attention path to perturbation priors. The model then commits only the current-stage predictions into the evolving expression state, while executor state and committed expression values are carried forward to condition later stages.

This separation between lookahead and commitment lets each stage preview genes that will be committed shortly afterward without writing those preview predictions into the current state. The \textbf{outer loop}, indexed by $T$, repeats the staged rollout through recurrent scorer state: each pass can revisit the learned gene ordering through latent recurrence, but endpoint expression is read out only from the final pass.

The same rollout exposes three internal views for analysis: a \textbf{stage view}, a \textbf{global-rank view}, and a \textbf{local-rank view}. Section~\ref{sec:interpreting_rollouts} defines these views and uses them to test whether the learned computation recovers biological structure.

We use $G$ for the number of genes, $K$ for the number of \textbf{inner-loop stages}, and $T$ for the number of \textbf{outer-loop passes}. We index genes by $i \in \{1,\ldots,G\}$, inner-loop stages by $k \in \{1,\ldots,K\}$, and outer-loop passes by $t \in \{1,\ldots,T\}$. During outer-loop pass $t$ and inner-loop stage $k$, the model maintains a partial expression state $x_{t,k}$ and a set of genes committed so far, $A_{t,k}$. After the final stage of the final pass, the endpoint prediction is $\hat{x}=x_{T,K}$ and is supervised against $x^\star$. Endpoint supervision and lookahead supervision on near-future genes train the model to decompose endpoint prediction into staged commitments without requiring ground-truth order labels. Recurrent executor and scorer states carry information across commit boundaries.

\subsection{Inner-Loop Ranking and Local Execution}
At stage $k$ of outer-loop pass $t$, Looped X-Cell represents gene $i$ using its identity, current expression value, and commit/perturbation flags:
\begin{equation}
    h_{t,k,i} = E_g(i) + E_v(x_{t,k-1,i}) + E_m(m_{t,k,i}),
\end{equation}
where $E_g$ is the gene embedding, $E_v$ is the continuous value encoder inherited from X-Cell, and $E_m$ encodes stage/perturbation flags when enabled. For cell-set inputs, the corresponding gene features are averaged across cells for scoring; $H_{t,k}$ denotes the resulting gene representations. The global scorer cross-attends these features to perturbation-prior tokens $P(p)$, which may include learned perturbation identity embeddings and external biological priors:
\begin{equation}
    s_{t,k}
    =
    \mathrm{GlobalScorer}_{\theta}(H_{t,k}, P(p))
    =
    \mathrm{ScoreHead}_{\theta}\left(\mathrm{CrossAttn}_{\theta}(H_{t,k}, P(p))\right)
    \in \mathbb{R}^{G}.
\end{equation}

This \textbf{global scorer} provides the stage-level plan at the pseudobulk level: it averages gene features across the input cells and ranks unresolved genes according to the current partial expression state and perturbation context. The resulting ranks are therefore perturbation-conditioned internal features, reflecting the current expression state together with the perturbation priors available to the scorer.

The global plan supplies a local bucket $L_{t,k}$ containing genes selected for current-stage commitment and additional genes considered for lookahead. The formal selection of the commit set is given in Section~\ref{sec:staged_commitment}. Within the bucket, a \textbf{local scorer} uses a summary $\bar h_{t,k,L}$ to score each gene for each single cell:
\begin{equation}
    \ell_{t,k,i}
    =
    \mathrm{LocalScorer}_{\phi}(h_{t,k,i}, \bar{h}_{t,k,L})
    =
    \left(W_{\ell}\,\sigma(W_q h_{t,k,i})\right)^\top \bar{h}_{t,k,L},
    \qquad i \in L_{t,k}.
\end{equation}
Here $L_{t,k}$ denotes the bucket and $\ell_{t,k,i}$ the local score of gene $i$. A softsort operator converts these scores into an ordered sequence for the Mamba executor. In the grouped-sort setting, current-stage genes precede lookahead genes, preserving a current-stage prefix in the executor sequence.

Mamba executor blocks process the ordered sequence around the X-Cell cross-attention operations to perturbation-prior tokens. In the selected Replogle-Nadig model, these executor blocks are placed at backbone indices 2, 5, 8, and 11. Mamba state is carried forward across inner-loop stages within the same outer-loop pass. When lookahead genes are present, only the CLS token and current-stage committed prefix update the carried Mamba cache. Consequently, later stages can use executor state produced for earlier
commitments without carrying lookahead-token state forward. Unresolved
genes may still contribute their available input features to global
scoring and lookahead processing; the restriction applies to committed
predictions and the state carried between stages.

\subsection{Staged Commitment and Lookahead Learning}
\label{sec:staged_commitment}

The module stack above defines a perturbation-conditioned compute path; staged commitment and lookahead supervision make that path trainable. Given the global scores $s_{t,k}$, a straight-through top-$q_k$ operator selects the current-stage commit set,
\begin{equation}
    C_{t,k} = \operatorname{ST}_{\mathrm{Top}K}\left(s_{t,k}, q_k; \{1,\ldots,G\} \setminus A_{t,k-1}\right),
\end{equation}
using hard top-$k$ selection in the forward pass and a soft relaxation for gradients. This creates discrete inner-loop stages while keeping the stage assignment trainable.

For a selected gene $i \in C_{t,k}$, the stage decoder predicts $\hat{x}_{t,k,i}$. The commit operator updates only selected genes,
\begin{equation}
    x_{t,k,i} =
    \begin{cases}
        \hat{x}_{t,k,i}, & i \in C_{t,k}, \\
        x_{t,k-1,i}, & i \notin C_{t,k}.
    \end{cases}
\end{equation}
Thus the inner loop constructs the endpoint progressively rather than predicting all genes simultaneously.

The hard stage assignment alone does not guarantee a meaningful order. Looped X-Cell therefore trains each stage to anticipate genes that will be committed shortly after it. For non-final stage $k$, the model predicts values for a lookahead bucket $L_{t,k}$ that is larger than the commit set $C_{t,k}$. The lookahead loss is applied only to genes in this bucket that are committed in the next stage,
\begin{equation}
    \mathcal{L}_{\mathrm{lookahead}}
    =
    \frac{1}{Z}
    \sum_{t,k}
    \sum_{i \in L_{t,k} \cap C_{t,k+1}}
    w_{t,k,i}\,
    \left|\hat{x}^{\mathrm{look}}_{t,k,i} - x^\star_i\right|,
\end{equation}
where $w_{t,k,i}$ is the straight-through lookahead weight and $Z$ normalizes over active terms. This loss is the main intermediate supervision on the learned ordering. In the selected Looped X-Cell runs, the base X-Cell endpoint and auxiliary losses are applied to the final readout, so the intermediate stages are organized primarily through routing, local ordering, Mamba state carry-forward, and lookahead pressure.

\subsection{Outer-Loop Recurrence}
\label{sec:outer_loop}

The outer loop repeats the full inner-loop rollout. When multiple passes are used, Looped X-Cell carries scorer-latent state between passes rather than feeding a predicted endpoint back as the next expression input. Let $Z_{\mathrm{ctrl}}=E_g+E_v(x_c)$ be the control-anchored scorer latent state. After outer-loop pass $t$, the inner loop returns an updated scorer latent $\tilde{Z}_t$ over committed genes. The next outer-loop pass scores genes using a control-residual latent skip,
\begin{equation}
    Z_{t+1} = Z_{\mathrm{ctrl}} + \alpha\,\tilde{Z}_t,
\end{equation}
where $\alpha$ is a learnable skip coefficient. This allows the model to revisit its gene ordering while anchoring each pass to the control input. The endpoint prediction and inherited backbone losses are taken from the final pass.

This recurrence choice also separates repeated latent computation from repeated expression-value prediction. In the recurrence comparisons in Appendix~\ref{app:technical_ablations}, feeding predicted values forward can accumulate error under additional test-time passes, whereas the control-anchored scorer-latent variant remains stable. We therefore use the outer loop to study whether another pass can reorganize the rollout without requiring expression-value carry-forward.

\subsection{Training Objective}

Looped X-Cell inherits the endpoint perturbation losses used by X-Cell fine-tuning and adds rollout-specific supervision. We write the training objective as
\begin{equation}
\mathcal{L} =
\mathcal{L}_{\mathrm{XCell}}(\hat{x}, x^\star)
+ \lambda_{\mathrm{lookahead}}\mathcal{L}_{\mathrm{lookahead}}
+ \lambda_{\mathrm{reg}}\mathcal{L}_{\mathrm{rollout\ reg}},
\end{equation}
where $\mathcal{L}_{\mathrm{XCell}}$ denotes the endpoint and backbone auxiliary losses used in X-Cell fine-tuning. Details of model initialization, inherited auxiliary losses, and the rollout-specific sparsity regularizer are provided in Appendix~\ref{app:model_init} and \ref{app:model_losses}. The main architectural contribution is the learned rollout; the inherited auxiliary terms are held fixed across the primary comparisons unless explicitly ablated.

\definecolor{loopedhighlight}{RGB}{230,244,234}
\definecolor{baselinegray}{gray}{0.95}
\definecolor{ablationblue}{RGB}{0,0,0}
\providecommand{\benchmarkheader}[1]{{\footnotesize\bfseries #1}}


\definecolor{loopedhighlight}{RGB}{230,244,234}
\definecolor{baselinegray}{gray}{0.95}
\definecolor{ablationblue}{RGB}{0,0,0}
\providecommand{\benchmarkheader}[1]{{\scriptsize\bfseries #1}}


\providecommand{\benchmarkcontrol}[1]{%
  \makebox[0pt][l]{#1}%
  \hphantom{$0.0000 \pm {\scriptstyle 0.0000}$}%
}

\begin{table*}[t]
\centering
\caption{\textbf{Main Replogle--Nadig benchmark.}
Held-out perturbation prediction across four cell contexts
\citep{replogle2022mapping,nadig2025transcriptome,adduri2026state}.
For scGPT \citep{cui2024scgpt}, scDFM \citep{yu2026scdfm},
X-Cell \citep{wang2026xcell}, and Looped X-Cell, values are means
$\pm$ SD across five training seeds. Linear reports the mean $\pm$ SD across five sampling seeds.
Both use seeds 42, 0, 1, 2, and 3.
CellGemma \citep{wang2026cellgemma} is reported once per context using
the released weights without additional fine-tuning. Control uses fixed
reference cells without resampling. Its Pearson $\Delta$ is undefined,
and its Overlap@N and DE metrics were not computed (--).
DE LFC is the Spearman correlation between predicted and observed log
fold changes for differentially expressed genes. Arrows indicate the
preferred direction. Bold and underlined values mark the best and
second-best distinct displayed scores within each context, respectively.}
\label{tab:main_benchmark}

\begin{threeparttable}
\small
\setlength{\tabcolsep}{2.5pt}
\renewcommand{\arraystretch}{1.12}

\newcommand{\benchsingle}[1]{$#1\hphantom{{}\pm{\scriptstyle 0.0000}}$}

\resizebox{\textwidth}{!}{%
\begin{tabular}{@{}llcccccc@{}}
\toprule
\benchmarkheader{Context} & \benchmarkheader{Model}
& \benchmarkheader{MAE $\downarrow$}
& \benchmarkheader{\shortstack{Pearson\\$\Delta$ $\uparrow$}}
& \benchmarkheader{Overlap@N $\uparrow$}
& \benchmarkheader{\shortstack{DE\\Dir. $\uparrow$}}
& \benchmarkheader{\shortstack{DE\\LFC $\uparrow$}}
& \benchmarkheader{\shortstack{L2\\Discrimination $\uparrow$}} \\
\midrule

\multirow{7}{*}{\textbf{HepG2}}
& \cellcolor{baselinegray}Control
& \cellcolor{baselinegray}\benchmarkcontrol{$0.0813$}
& \cellcolor{baselinegray}\benchmarkcontrol{--}
& \cellcolor{baselinegray}\benchmarkcontrol{--}
& \cellcolor{baselinegray}\benchmarkcontrol{--}
& \cellcolor{baselinegray}\benchmarkcontrol{--}
& \cellcolor{baselinegray}\benchmarkcontrol{$0.5013$} \\

& \cellcolor{baselinegray}Linear
& \cellcolor{baselinegray}$0.0843 \pm {\scriptstyle 0.0001}$
& \cellcolor{baselinegray}$0.2292 \pm {\scriptstyle 0.0013}$
& \cellcolor{baselinegray}$0.1678 \pm {\scriptstyle 0.0005}$
& \cellcolor{baselinegray}$0.6144 \pm {\scriptstyle 0.0021}$
& \cellcolor{baselinegray}$0.3545 \pm {\scriptstyle 0.0011}$
& \cellcolor{baselinegray}$0.7054 \pm {\scriptstyle 0.0026}$ \\

& scGPT
& $0.0807 \pm {\scriptstyle 0.0002}$
& $0.1872 \pm {\scriptstyle 0.0026}$
& $0.2159 \pm {\scriptstyle 0.0098}$
& $0.6834 \pm {\scriptstyle 0.0070}$
& $0.4469 \pm {\scriptstyle 0.0229}$
& $0.6732 \pm {\scriptstyle 0.0033}$ \\

& scDFM
& $0.0903 \pm {\scriptstyle 0.0007}$
& $0.4591 \pm {\scriptstyle 0.0044}$
& $0.2548 \pm {\scriptstyle 0.0008}$
& $0.8604 \pm {\scriptstyle 0.0026}$
& $0.7609 \pm {\scriptstyle 0.0029}$
& $0.7400 \pm {\scriptstyle 0.0034}$ \\

& CellGemma
& \benchsingle{0.0766}
& \benchsingle{0.4908}
& \benchsingle{0.2848}
& \benchsingle{0.8956}
& \benchsingle{0.8321}
& \benchsingle{0.5318} \\

& X-Cell
& $\underline{0.0669} \pm {\scriptstyle 0.0003}$
& $\underline{0.6604} \pm {\scriptstyle 0.0031}$
& $\underline{0.3618} \pm {\scriptstyle 0.0028}$
& $\underline{0.9433} \pm {\scriptstyle 0.0029}$
& $\underline{0.8404} \pm {\scriptstyle 0.0071}$
& $\underline{0.8462} \pm {\scriptstyle 0.0033}$ \\

& \cellcolor{loopedhighlight}\textbf{Looped X-Cell}
& \cellcolor{loopedhighlight}$\mathbf{0.0618} \pm {\scriptstyle 0.0005}$
& \cellcolor{loopedhighlight}$\mathbf{0.6838} \pm {\scriptstyle 0.0033}$
& \cellcolor{loopedhighlight}$\mathbf{0.3739} \pm {\scriptstyle 0.0044}$
& \cellcolor{loopedhighlight}$\mathbf{0.9639} \pm {\scriptstyle 0.0014}$
& \cellcolor{loopedhighlight}$\mathbf{0.8941} \pm {\scriptstyle 0.0034}$
& \cellcolor{loopedhighlight}$\mathbf{0.8512} \pm {\scriptstyle 0.0150}$ \\

\midrule

\multirow{7}{*}{\textbf{Jurkat}}
& \cellcolor{baselinegray}Control
& \cellcolor{baselinegray}\benchmarkcontrol{$0.0955$}
& \cellcolor{baselinegray}\benchmarkcontrol{--}
& \cellcolor{baselinegray}\benchmarkcontrol{--}
& \cellcolor{baselinegray}\benchmarkcontrol{--}
& \cellcolor{baselinegray}\benchmarkcontrol{--}
& \cellcolor{baselinegray}\benchmarkcontrol{$0.5016$} \\

& \cellcolor{baselinegray}Linear
& \cellcolor{baselinegray}$0.0990 \pm {\scriptstyle 0.0001}$
& \cellcolor{baselinegray}$0.1877 \pm {\scriptstyle 0.0014}$
& \cellcolor{baselinegray}$0.1127 \pm {\scriptstyle 0.0013}$
& \cellcolor{baselinegray}$0.6314 \pm {\scriptstyle 0.0020}$
& \cellcolor{baselinegray}$0.2841 \pm {\scriptstyle 0.0031}$
& \cellcolor{baselinegray}$0.7149 \pm {\scriptstyle 0.0023}$ \\

& scGPT
& $0.1008 \pm {\scriptstyle 0.0001}$
& $0.0492 \pm {\scriptstyle 0.0029}$
& $0.1068 \pm {\scriptstyle 0.0015}$
& $0.5544 \pm {\scriptstyle 0.0018}$
& $0.2365 \pm {\scriptstyle 0.0079}$
& $0.5875 \pm {\scriptstyle 0.0025}$ \\

& scDFM
& $0.1077 \pm {\scriptstyle 0.0013}$
& $0.4102 \pm {\scriptstyle 0.0057}$
& $0.1607 \pm {\scriptstyle 0.0015}$
& $0.8355 \pm {\scriptstyle 0.0034}$
& $0.6718 \pm {\scriptstyle 0.0051}$
& $0.6997 \pm {\scriptstyle 0.0048}$ \\

& CellGemma
& \benchsingle{0.0949}
& \benchsingle{0.4155}
& \benchsingle{0.1928}
& \benchsingle{0.8883}
& \benchsingle{0.7617}
& \benchsingle{0.6326} \\

& X-Cell
& $\underline{0.0862} \pm {\scriptstyle 0.0006}$
& $\underline{0.6320} \pm {\scriptstyle 0.0020}$
& $\underline{0.2313} \pm {\scriptstyle 0.0039}$
& $\underline{0.9406} \pm {\scriptstyle 0.0017}$
& $\underline{0.7819} \pm {\scriptstyle 0.0049}$
& $\underline{0.7912} \pm {\scriptstyle 0.0040}$ \\

& \cellcolor{loopedhighlight}\textbf{Looped X-Cell}
& \cellcolor{loopedhighlight}$\mathbf{0.0772} \pm {\scriptstyle 0.0019}$
& \cellcolor{loopedhighlight}$\mathbf{0.6553} \pm {\scriptstyle 0.0047}$
& \cellcolor{loopedhighlight}$\mathbf{0.2440} \pm {\scriptstyle 0.0052}$
& \cellcolor{loopedhighlight}$\mathbf{0.9578} \pm {\scriptstyle 0.0037}$
& \cellcolor{loopedhighlight}$\mathbf{0.8053} \pm {\scriptstyle 0.0078}$
& \cellcolor{loopedhighlight}$\mathbf{0.8021} \pm {\scriptstyle 0.0187}$ \\

\midrule

\multirow{7}{*}{\textbf{K562}}
& \cellcolor{baselinegray}Control
& \cellcolor{baselinegray}\benchmarkcontrol{$0.0781$}
& \cellcolor{baselinegray}\benchmarkcontrol{--}
& \cellcolor{baselinegray}\benchmarkcontrol{--}
& \cellcolor{baselinegray}\benchmarkcontrol{--}
& \cellcolor{baselinegray}\benchmarkcontrol{--}
& \cellcolor{baselinegray}\benchmarkcontrol{$0.5018$} \\

& \cellcolor{baselinegray}Linear
& \cellcolor{baselinegray}$0.0834 \pm {\scriptstyle 0.0000}$
& \cellcolor{baselinegray}$0.2365 \pm {\scriptstyle 0.0006}$
& \cellcolor{baselinegray}$0.1567 \pm {\scriptstyle 0.0005}$
& \cellcolor{baselinegray}$0.6377 \pm {\scriptstyle 0.0010}$
& \cellcolor{baselinegray}$0.4008 \pm {\scriptstyle 0.0028}$
& \cellcolor{baselinegray}$\underline{0.8264} \pm {\scriptstyle 0.0027}$ \\

& scGPT
& $0.0796 \pm {\scriptstyle 0.0001}$
& $0.1291 \pm {\scriptstyle 0.0044}$
& $0.1470 \pm {\scriptstyle 0.0054}$
& $0.7160 \pm {\scriptstyle 0.0067}$
& $0.4521 \pm {\scriptstyle 0.0315}$
& $0.5639 \pm {\scriptstyle 0.0030}$ \\

& scDFM
& $0.0901 \pm {\scriptstyle 0.0008}$
& $0.4320 \pm {\scriptstyle 0.0018}$
& $0.2169 \pm {\scriptstyle 0.0024}$
& $0.8681 \pm {\scriptstyle 0.0021}$
& $0.7801 \pm {\scriptstyle 0.0035}$
& $0.7103 \pm {\scriptstyle 0.0066}$ \\

& CellGemma
& \benchsingle{0.0760}
& \benchsingle{0.4819}
& \benchsingle{0.2688}
& \benchsingle{0.9211}
& \benchsingle{\underline{0.8379}}
& \benchsingle{0.6822} \\

& X-Cell
& $\underline{0.0696} \pm {\scriptstyle 0.0008}$
& $\underline{0.6498} \pm {\scriptstyle 0.0031}$
& $\mathbf{0.3160} \pm {\scriptstyle 0.0043}$
& $\underline{0.9427} \pm {\scriptstyle 0.0067}$
& $0.8079 \pm {\scriptstyle 0.0223}$
& $0.8164 \pm {\scriptstyle 0.0068}$ \\

& \cellcolor{loopedhighlight}\textbf{Looped X-Cell}
& \cellcolor{loopedhighlight}$\mathbf{0.0631} \pm {\scriptstyle 0.0032}$
& \cellcolor{loopedhighlight}$\mathbf{0.6771} \pm {\scriptstyle 0.0069}$
& \cellcolor{loopedhighlight}$\underline{0.3145} \pm {\scriptstyle 0.0085}$
& \cellcolor{loopedhighlight}$\mathbf{0.9705} \pm {\scriptstyle 0.0045}$
& \cellcolor{loopedhighlight}$\mathbf{0.9008} \pm {\scriptstyle 0.0019}$
& \cellcolor{loopedhighlight}$\mathbf{0.8347} \pm {\scriptstyle 0.0333}$ \\

\midrule

\multirow{7}{*}{\textbf{RPE1}}
& \cellcolor{baselinegray}Control
& \cellcolor{baselinegray}\benchmarkcontrol{$0.1093$}
& \cellcolor{baselinegray}\benchmarkcontrol{--}
& \cellcolor{baselinegray}\benchmarkcontrol{--}
& \cellcolor{baselinegray}\benchmarkcontrol{--}
& \cellcolor{baselinegray}\benchmarkcontrol{--}
& \cellcolor{baselinegray}\benchmarkcontrol{$0.5016$} \\

& \cellcolor{baselinegray}Linear
& \cellcolor{baselinegray}$0.1065 \pm {\scriptstyle 0.0001}$
& \cellcolor{baselinegray}$0.3051 \pm {\scriptstyle 0.0017}$
& \cellcolor{baselinegray}$0.1985 \pm {\scriptstyle 0.0008}$
& \cellcolor{baselinegray}$0.6522 \pm {\scriptstyle 0.0017}$
& \cellcolor{baselinegray}$0.3944 \pm {\scriptstyle 0.0023}$
& \cellcolor{baselinegray}$0.5555 \pm {\scriptstyle 0.0011}$ \\

& scGPT
& $0.0936 \pm {\scriptstyle 0.0002}$
& $0.4796 \pm {\scriptstyle 0.0058}$
& $0.3211 \pm {\scriptstyle 0.0067}$
& $0.8006 \pm {\scriptstyle 0.0020}$
& $0.6571 \pm {\scriptstyle 0.0090}$
& $0.6619 \pm {\scriptstyle 0.0038}$ \\

& scDFM
& $0.1006 \pm {\scriptstyle 0.0021}$
& $0.5840 \pm {\scriptstyle 0.0141}$
& $0.3221 \pm {\scriptstyle 0.0051}$
& $0.8701 \pm {\scriptstyle 0.0049}$
& $0.7779 \pm {\scriptstyle 0.0054}$
& $0.7059 \pm {\scriptstyle 0.0064}$ \\

& CellGemma
& \benchsingle{0.0916}
& \benchsingle{0.6464}
& \benchsingle{0.4015}
& \benchsingle{0.9208}
& \benchsingle{0.8064}
& \benchsingle{0.5612} \\

& X-Cell
& $\underline{0.0782} \pm {\scriptstyle 0.0006}$
& $\underline{0.7435} \pm {\scriptstyle 0.0019}$
& $\underline{0.4404} \pm {\scriptstyle 0.0018}$
& $\underline{0.9442} \pm {\scriptstyle 0.0011}$
& $\underline{0.8527} \pm {\scriptstyle 0.0013}$
& $\underline{0.8061} \pm {\scriptstyle 0.0021}$ \\

& \cellcolor{loopedhighlight}\textbf{Looped X-Cell}
& \cellcolor{loopedhighlight}$\mathbf{0.0706} \pm {\scriptstyle 0.0022}$
& \cellcolor{loopedhighlight}$\mathbf{0.7656} \pm {\scriptstyle 0.0064}$
& \cellcolor{loopedhighlight}$\mathbf{0.4506} \pm {\scriptstyle 0.0098}$
& \cellcolor{loopedhighlight}$\mathbf{0.9654} \pm {\scriptstyle 0.0034}$
& \cellcolor{loopedhighlight}$\mathbf{0.8844} \pm {\scriptstyle 0.0033}$
& \cellcolor{loopedhighlight}$\mathbf{0.8291} \pm {\scriptstyle 0.0176}$ \\

\bottomrule
\end{tabular}%
}
\end{threeparttable}
\end{table*}

\subsection{Interpreting Learned Rollouts}
\label{sec:interpreting_rollouts}

The rollout exposes three internal views. The \textbf{stage view} assigns each gene to the inner-loop stage $k$ in which it is committed. The \textbf{global-rank view} orders genes by concatenating stages and their local within-stage orders, producing a full learned gene rollout. The \textbf{local-rank view} orders genes only within a stage or bucket. These views are model-derived features, not measured biological time. We use them to test whether the learned computation recovers pathway and protein-complex structure.

\section{Experiments}
\label{sec:experiments}

We organize the experiments around endpoint prediction, component ablations, biological recovery, and looped computation. We first evaluate held-out perturbation prediction across four Replogle-Nadig contexts \citep{replogle2022mapping,nadig2025transcriptome}, comparing Looped X-Cell against {Control,} a linear baseline,
scGPT \citep{cui2024scgpt}, {scDFM \citep{yu2026scdfm},} CellGemma~\citep{wang2026cellgemma}
and the fine-tuned X-Cell model \citep{wang2026xcell}. We then ablate model components on the HepG2 benchmark to assess the contributions of staged global ranking, lookahead supervision, local sequence execution, recurrent state carryover, and sparsity. Next, we test whether the learned ranks and stages recover known biological structure, including Reactome pathways \citep{ragueneau2026reactome} and CORUM protein-complex structure \citep{steinkamp2025corum}. Finally, we vary the number of inner-loop stages $K$ and outer-loop passes $T$ to ask how rollout resolution and recurrent depth affect endpoint accuracy and learned biological organization.

\subsection{Held-Out Endpoint Prediction on Replogle-Nadig}
\label{sec:replogle_endpoint}

{Our primary endpoint benchmark evaluates few-shot perturbation prediction across four cellular contexts (HepG2, Jurkat, K562, and RPE1) in the Replogle--Nadig dataset \citep{replogle2022mapping,nadig2025transcriptome}, following the task setup described in Appendix~\ref{app:datasets}.} Table 1 specifies how results were aggregated for each method. For methods fine-tuned in this study, training for each test context uses perturbations from the other three contexts and a subset of perturbations from the test context. We evaluate all methods on the same set of up to 380 perturbations held out in that context. Each evaluated perturbation appeared during fine-tuning in at least one other context. Table~\ref{tab:main_benchmark} reports MAE, Pearson $\Delta$, Overlap@N, DE-direction agreement, DE LFC, and centroid accuracy {\citep{vinas2026systema}}, from the \texttt{cell-eval} package \citep{adduri2026state}. Metrics are averaged over held-out perturbations within each run and reported as mean $\pm$ SD across five seeds where applicable (Appendix~\ref{app:metrics}). {Under matched train--test splits and inference protocols, Looped X-Cell consistently improves MAE, Pearson $\Delta$, DE-direction agreement, and DE LFC over fine-tuned X-Cell in all four contexts, with comparable or better Overlap@N.}

\subsection{Component Ablations for HepG2 Endpoint Prediction}
\label{sec:inner_ablation}

\begin{table*}[t]
\caption{\textbf{Inner-loop component ablations on Replogle-Nadig HepG2.}
White rows report component additions and the local-rank ablation.
Indented gray rows replace global ordering in the staged-only setting and are not part of the cumulative sequence.
Fixed control-mean and control-variance orders are computed from training control cells within each cellular context and held unchanged during training and evaluation.
Staged-only ordering controls use a preview multiplier of 2 without auxiliary lookahead loss.
All staged variants use four inner-loop stages. All reported results use the same three training seeds, 42, 0, and 1 ($n=3$). Metrics are mean $\pm$ sample s.d. Lower is better for MAE; higher is better for all other metrics.}
\vspace{0.5em}
\label{tab:ablation}
\centering
\footnotesize
\setlength{\tabcolsep}{4pt}
\renewcommand{\arraystretch}{1.08}

\resizebox{\textwidth}{!}{%
\begin{tabular}{lcccccc}
\toprule
\textbf{Inner-loop Setting}
& \textbf{MAE $\downarrow$}
& \textbf{Pearson $\Delta$ $\uparrow$}
& \textbf{Overlap@N $\uparrow$}
& \textbf{DE Dir. $\uparrow$}
& \textbf{DE LFC $\uparrow$}
& \textbf{Centroid Acc. $\uparrow$} \\
\midrule

X-Cell {\scriptsize ($n=3$)}
& $0.0668 \pm {\scriptstyle 0.0001}$
& $0.6598 \pm {\scriptstyle 0.0040}$
& $0.3618 \pm {\scriptstyle 0.0040}$
& $0.9433 \pm {\scriptstyle 0.0040}$
& $0.8404 \pm {\scriptstyle 0.0091}$
& $0.8454 \pm {\scriptstyle 0.0045}$ \\

\midrule

\textbf{$+$ Global rank $+$ staged rollout}
& $0.0632 \pm {\scriptstyle 0.0010}$
& $0.6852 \pm {\scriptstyle 0.0019}$
& $0.3642 \pm {\scriptstyle 0.0066}$
& $0.9645 \pm {\scriptstyle 0.0011}$
& $0.8948 \pm {\scriptstyle 0.0009}$
& $0.8446 \pm {\scriptstyle 0.0078}$ \\

\rowcolor[gray]{0.95}
\quad \ablationnew{Random order}
& \ablationnew{$0.0648 \pm {\scriptstyle 0.0001}$}
& \ablationnew{$0.6781 \pm {\scriptstyle 0.0011}$}
& \ablationnew{$0.3331 \pm {\scriptstyle 0.0006}$}
& \ablationnew{$0.9630 \pm {\scriptstyle 0.0004}$}
& \ablationnew{$0.8946 \pm {\scriptstyle 0.0004}$}
& \ablationnew{$0.8585 \pm {\scriptstyle 0.0052}$} \\

\rowcolor[gray]{0.95}
\quad \ablationnew{Fixed control-mean order}
& \ablationnew{$0.0645 \pm {\scriptstyle 0.0002}$}
& \ablationnew{$0.6706 \pm {\scriptstyle 0.0023}$}
& \ablationnew{$0.3518 \pm {\scriptstyle 0.0026}$}
& \ablationnew{$0.9612 \pm {\scriptstyle 0.0010}$}
& \ablationnew{$0.8783 \pm {\scriptstyle 0.0037}$}
& \ablationnew{$0.8612 \pm {\scriptstyle 0.0011}$} \\

\rowcolor[gray]{0.95}
\quad \ablationnew{Fixed control-variance order}
& \ablationnew{$0.0627 \pm {\scriptstyle 0.0003}$}
& \ablationnew{$0.6764 \pm {\scriptstyle 0.0022}$}
& \ablationnew{$0.3574 \pm {\scriptstyle 0.0022}$}
& \ablationnew{$0.9631 \pm {\scriptstyle 0.0006}$}
& \ablationnew{$0.8939 \pm {\scriptstyle 0.0007}$}
& \ablationnew{$0.8625 \pm {\scriptstyle 0.0015}$} \\

\addlinespace[2pt]

\textbf{$+$ Lookahead supervision}
& $0.0611 \pm {\scriptstyle 0.0004}$
& $0.6865 \pm {\scriptstyle 0.0009}$
& $0.3817 \pm {\scriptstyle 0.0008}$
& $0.9645 \pm {\scriptstyle 0.0007}$
& $0.8948 \pm {\scriptstyle 0.0012}$
& $0.8519 \pm {\scriptstyle 0.0018}$ \\

$+$ Local rank $+$ Mamba executor
& $0.0619 \pm {\scriptstyle 0.0003}$
& $0.6834 \pm {\scriptstyle 0.0023}$
& $0.3683 \pm {\scriptstyle 0.0067}$
& $0.9637 \pm {\scriptstyle 0.0004}$
& $0.8912 \pm {\scriptstyle 0.0034}$
& $0.8550 \pm {\scriptstyle 0.0103}$ \\

$+$ Recurrent Mamba state carryover
& $0.0613 \pm {\scriptstyle 0.0005}$
& $0.6844 \pm {\scriptstyle 0.0034}$
& $0.3782 \pm {\scriptstyle 0.0033}$
& $0.9640 \pm {\scriptstyle 0.0011}$
& $0.8950 \pm {\scriptstyle 0.0019}$
& $0.8479 \pm {\scriptstyle 0.0057}$ \\

$+$ Sparsity regularizer
& $0.0615 \pm {\scriptstyle 0.0010}$
& $0.6852 \pm {\scriptstyle 0.0005}$
& $0.3820 \pm {\scriptstyle 0.0024}$
& $0.9641 \pm {\scriptstyle 0.0008}$
& $0.8923 \pm {\scriptstyle 0.0016}$
& $0.8513 \pm {\scriptstyle 0.0020}$ \\

\ablationnew{$-$ Local rank (Global-rank Looped X-Cell)}
& \ablationnew{$0.0624 \pm {\scriptstyle 0.0011}$}
& \ablationnew{$0.6803 \pm {\scriptstyle 0.0028}$}
& \ablationnew{$0.3694 \pm {\scriptstyle 0.0108}$}
& \ablationnew{$0.9628 \pm {\scriptstyle 0.0008}$}
& \ablationnew{$0.8925 \pm {\scriptstyle 0.0034}$}
& \ablationnew{$0.8461 \pm {\scriptstyle 0.0116}$} \\

\midrule
\rowcolor{loopedhighlight}
\textbf{Looped X-Cell} {\scriptsize ($n=3$)}
& $0.0616 \pm {\scriptstyle 0.0006}$
& $0.6848 \pm {\scriptstyle 0.0032}$
& $0.3740 \pm {\scriptstyle 0.0058}$
& $0.9641 \pm {\scriptstyle 0.0004}$
& $0.8922 \pm {\scriptstyle 0.0024}$
& $0.8583 \pm {\scriptstyle 0.0039}$ \\

\bottomrule
\end{tabular}%
}
\end{table*}

We next investigate which looped components drive the HepG2 endpoint gains. In the cumulative ablation in Table~\ref{tab:ablation}, introducing global gene ranking and staged commitment reduces MAE from {$0.0668$ for fine-tuned X-Cell} to $0.0632$. {The staged rollout improves both MAE and Pearson $\Delta$ over fine-tuned X-Cell even when genes are ordered randomly or by a fixed ranking based on control mean or variance. Learned ordering yields slightly higher Pearson $\Delta$ and Overlap@N than these alternatives. Lookahead supervision helps the model learn the gene order by training each stage to predict expression values for genes selected for commitment at the next stage. With the rollout fixed at four stages, adding this loss reduces mean MAE from $0.0632$ to $0.0611$, the lowest among the variants tested, and increases mean Overlap@N from $0.3642$ to $0.3817$. It also reorganizes the learned rank structure (Appendix Figure~\ref{fig:supp_hepg2_lookahead_pathway_ablation}). Together, these results identify staged commitment and lookahead supervision as the main contributors to the HepG2 MAE gain. The remaining components support the full rollout by ordering genes within each stage, carrying executor state across stages, and regularizing gene selection. Across the six endpoint metrics, the full model performs comparably to or better than the variant with local ranking removed.}

\subsection{Learned Ranks Recover Pathway and Protein-Complex Structure}
\label{sec:learned_rank_biology}

\begin{figure}[t]
    \centering
    \begin{tikzpicture}
        \node[inner sep=0pt] (img) {
            \includegraphics[width=1.0\linewidth]{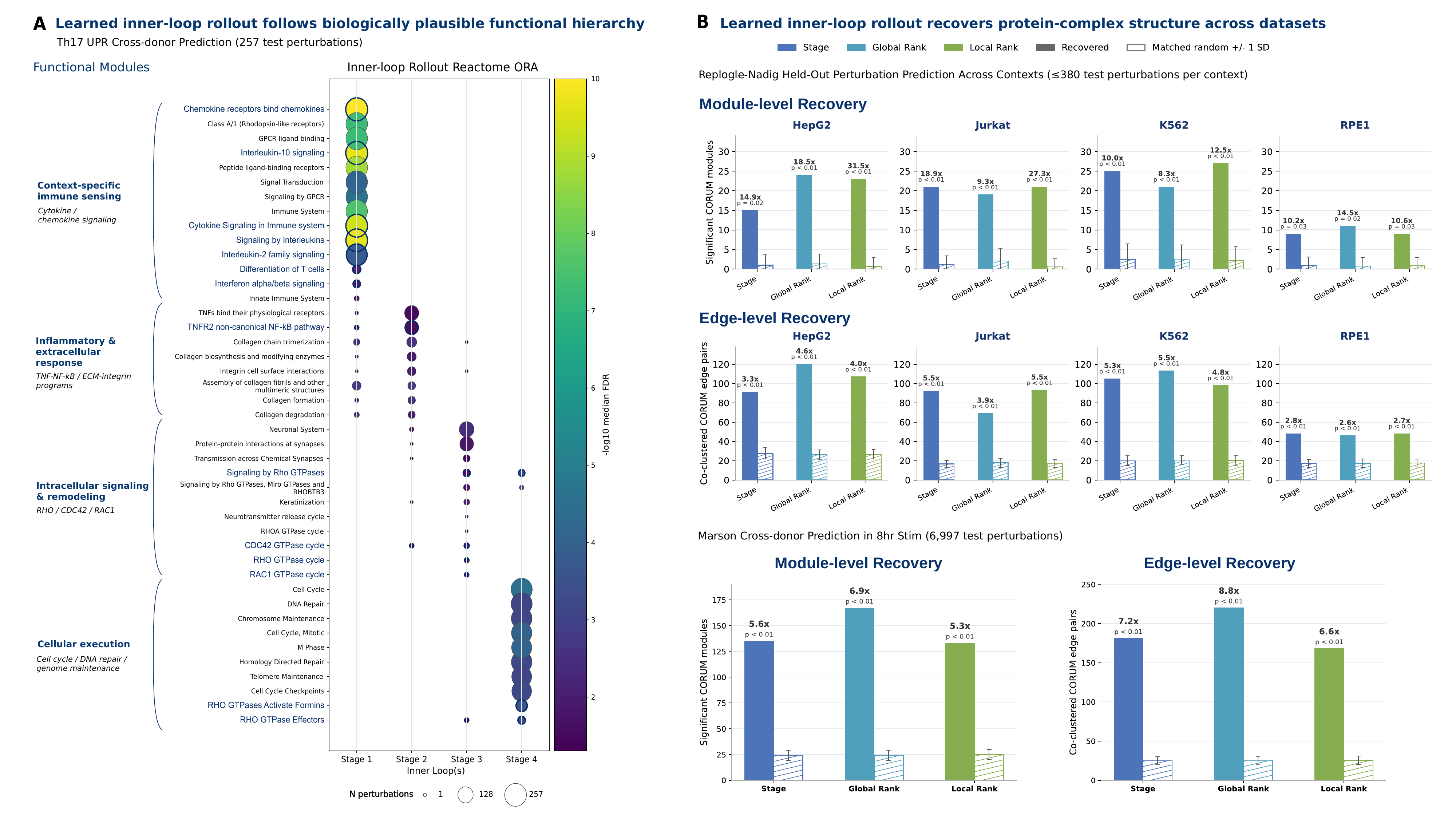}
        };
        \draw[white, line width=1pt] (img.south west) rectangle (img.north east);
    \end{tikzpicture}
    \caption{\textbf{Learned inner-loop rollout recovers pathway and protein-complex structure across perturbation settings.}
    (A) Reactome over-representation analysis of Th17 UPR cross-donor predictions across inner-loop stages. Bubble size indicates the number of held-out perturbations assigned to each enriched term, and color indicates $-\log_{10}$ median FDR. Terms are grouped into functional modules that progress from immune sensing and inflammatory response to intracellular remodeling and cellular execution programs.
    (B) CORUM recovery from learned internal representations. For Replogle-Nadig held-out perturbation prediction across four cell contexts and Marson cross-donor 8-hour stimulation prediction, we cluster perturbations using stage, global-rank, or local-rank features and test whether clusters recover known CORUM protein-complex modules or co-clustered CORUM edge pairs. Solid bars show recovered structure from learned representations; hatched bars show matched random controls with $\pm 1$ s.d.}
    \label{fig2:reactome_corum}
\end{figure}

Endpoint accuracy alone does not show whether the learned rollout carries biological structure.
We evaluated the performance of Looped X-Cell across multiple datasets, including public Marson genome-wide screens \citep{zhu2025genome} and our internal 386-gene Th17 UPR perturbation screen (Appendix~\ref{app:th17_dataset}) generated from primary human Th17 cells. In cross-donor prediction, Looped X-Cell achieved higher Pearson $\Delta$ than the linear baseline on both our internal Th17 UPR perturbation screen ($0.3075$ vs.\ $0.1303$) and the Marson genome-wide screen ($0.2009$ vs.\ $0.0202$), although the linear baseline achieved lower MAE in both settings (Appendix Table~\ref{tab:cross_donor_transfer}). We then examined whether genes ranked together belonged to the same Reactome pathways \citep{ragueneau2026reactome} and whether perturbations with similar rollouts targeted members of the same CORUM protein complexes \citep{steinkamp2025corum}. As a control, we repeated the CORUM analysis after shuffling the learned gene ranks.

{In Th17 UPR prediction, genes ranked highly in the early stages were enriched for immune-sensing and cytokine/chemokine pathways (Figure~\ref{fig2:reactome_corum}A). Extracellular remodeling and Rho-family signaling were enriched in intermediate stages, while cell-cycle and DNA-repair programs were enriched in late stages. In Marson, the same pathway analysis across 6,997 perturbations recovered immune signaling, antigen presentation, cell-cycle, and RNA-processing pathways (Appendix Figure~\ref{fig:supp_marson_reactome}). Among the 19 curated context--pathway pairs in Replogle--Nadig, the learned stages recovered 10 that neither the control-mean nor the control-variance ranking recovered, including all eight Jurkat immune terms (Appendix Table~\ref{tab:replogle_context_reactome_control}).}

{For the CORUM analysis, we clustered perturbations separately by stage assignments, global ranks, and local ranks. Across the four Replogle--Nadig contexts and the Marson transfer, each view recovered more CORUM modules and same-complex target pairs than its shuffled-rank control (Figure~\ref{fig2:reactome_corum}B; Appendix~\ref{app:reactome_corum}). In Marson, enrichment over shuffled-rank controls reached $6.9$-fold for CORUM modules and $8.8$-fold for same-complex target pairs, both with global rank. The recovered sets overlapped, but each view also made a unique contribution. Among the 273 distinct CORUM modules recovered in Marson, 11.0\% were unique to stage assignment, 31.5\% to global rank, and 12.5\% to local rank. Similarly, global rank accounted for the largest unique share of same-complex target pairs (32.3\% of 347 pairs; Appendix Figure~\ref{fig:corum_view_overlap}).} {The global scorer also cross-attends to five external priors (ESM-2, STRING, GenePT, DepMap, and JUMP-Cell Painting; Appendix~\ref{app:x-cell}). {Notably, each rollout view recovered more CORUM modules than predicted or observed expression (133--167 vs.\ 82 and 71), with 207 of 312 recovered annotations found by neither; the views are complementary, and combining them recovered 413 modules (Appendix Figure~\ref{fig:corum_rollout_expression_overlap}).} To isolate their contribution, we removed these prior tokens at inference in a HepG2 held-out model and still observed 3.0--6.0$\times$ enrichment over shuffled controls across all three views (Table~\ref{tab:corum_prior_input_ablation}).}

\subsection{Looped Compute Axes: Inner-Loop Resolution and Outer-Loop Recurrence}

\begin{figure}[t]
    \centering
    \begin{tikzpicture}
        \node[inner sep=0pt] (img) {
            \includegraphics[
                width=1.0\linewidth,
                trim=0 5in 4in 0.25in,
                clip
            ]{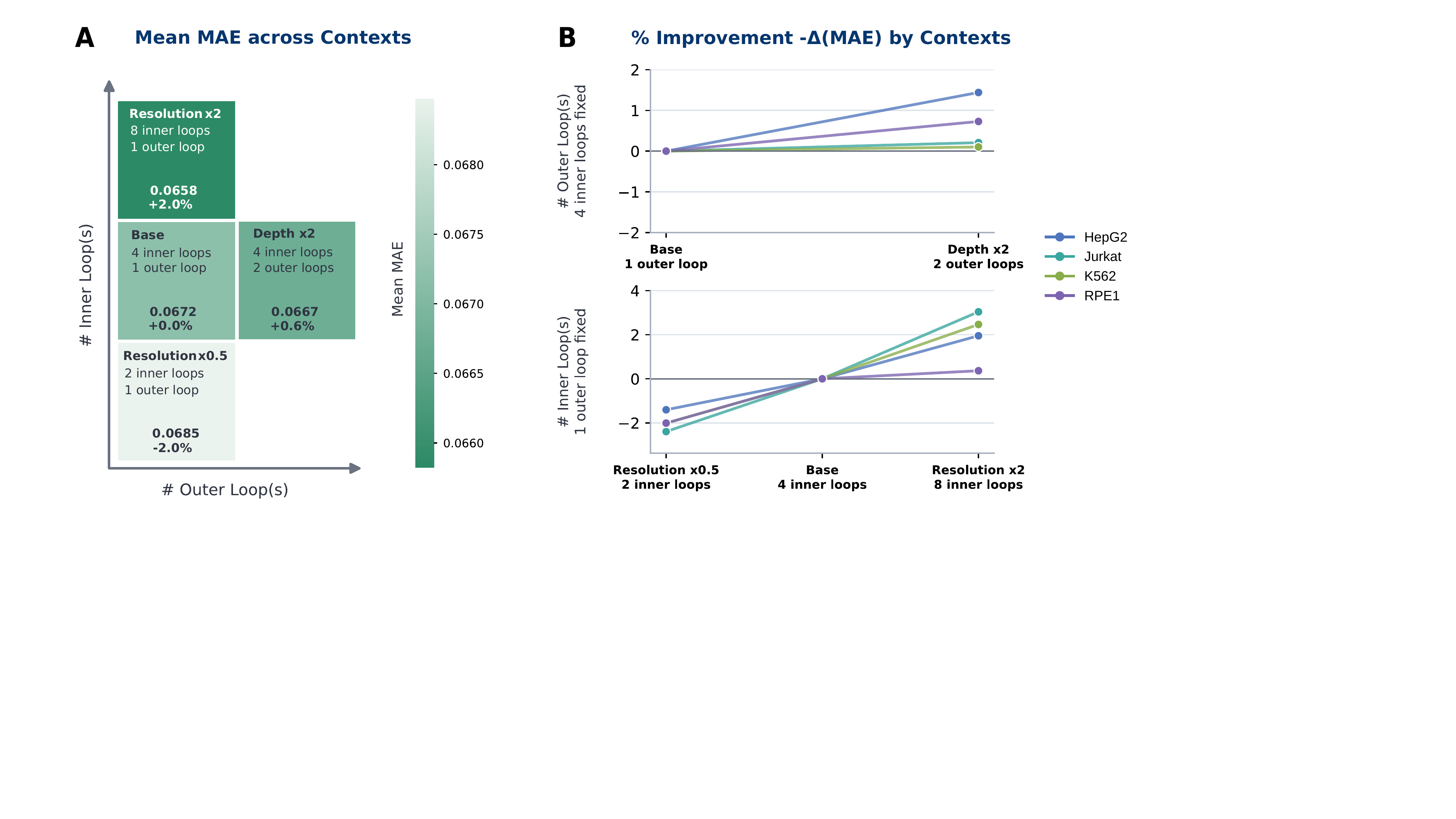}
        };
        \draw[white, line width=2pt] (img.south west) rectangle (img.north east);
    \end{tikzpicture}
    \caption{\textbf{Inner- and outer-loop compute axes for Looped X-Cell.}
    (A) Mean MAE across four Replogle-Nadig cellular contexts as a function of the number of inner loops and outer loops. The center setting uses 4 inner loops and 1 outer loop, the seed-42 instance of the architecture reported in Table~\ref{tab:main_benchmark}. Moving upward increases the number of inner-loop rollout steps while holding the outer loop fixed; moving right increases the number of recurrent outer-loop passes while holding the inner-loop resolution fixed. Each cell reports the four-context mean MAE and percent improvement relative to the 4-inner-loop, 1-outer-loop base.
    (B) Context-wise MAE improvement for the two one-dimensional compute sweeps. The outer-loop sweep compares the base model to a 2-outer-loop scorer-latent model with 4 inner loops fixed. The inner-loop sweep compares 2, 4, and 8 inner loops with 1 outer loop fixed. Positive values indicate lower MAE than the matched base setting.}
    \label{fig5:scaling_latent_scorer}
\end{figure}

We vary looped computation along the two axes exposed by Looped X-Cell: inner-loop rollout resolution and outer-loop recurrent depth. These axes spend computation in different parts of the looped model. Increasing $K$ decomposes a single endpoint prediction into more rank-and-commit stages, so the model resolves smaller gene subsets at each stage and learns a finer ordering over genes. Increasing $T$ repeats the staged rollout itself, allowing the model to revisit the gene ordering through recurrent scorer state before the final endpoint readout.

Figure~\ref{fig5:scaling_latent_scorer}A compares these two axes on the Replogle-Nadig benchmark, using the seed-42 instance of the 4-inner-loop, 1-outer-loop implementation from Table~\ref{tab:main_benchmark} as the base. In this train-time compute probe, inner-loop resolution gives the clearest endpoint effect where the four-context mean MAE improves in HepG2 as the number of inner-loop stages increases from 2 to 4 to 8, with additional \texttt{cell-eval} metrics reported in Appendix Table~\ref{tab:inner_loop_resolution_hepg2}. In contrast, outer-loop recurrence, which is more analogous to looping in sequence models \citep{dehghani2018universal,giannou2023looped}, behaves differently. We hypothesize that this reflects the continuous expression space in which virtual-cell predictors operate: directly carrying predicted expression values forward can compound value errors across passes. Consistent with this view, stability is sensitive to the recurrence implementation at training time (Appendix Table~\ref{tab:outer_loop_impl_hepg2}), and value carry-forward drifts under additional test-time passes (Appendix Table~\ref{tab:test_time_scaling_hepg2}). We therefore use a scorer-latent variant that follows a ``reason multiple times, read out once'' design: each pass revisits the learned gene ordering through a control-anchored latent skip, while expression values are read out only from the final pass. In the HepG2 test-time stability sweep, scorer-latent recurrence remains stable through $T=16$, whereas value carry-forward drifts under additional test-time passes.

The two-pass scorer-latent model gives only a modest endpoint gain, but the recurrent pass still changes the learned rank trace. In a Th17 two-loop pathway analysis, the second pass is not a duplicate of the first: Reactome terms shift from broad chemokine, GPCR, and DNA-repair programs toward more specific interferon and mitotic programs (Appendix Figure~\ref{fig:supp_th17_outer_loop_reactome}). Figure~\ref{fig5:scaling_latent_scorer}B shows the endpoint side of this distinction by context: increasing the number of inner-loop stages improves all four Replogle-Nadig settings, whereas adding a second scorer-latent outer loop gives smaller, context-dependent gains. We therefore treat inner-loop resolution as the stronger endpoint-scaling axis in the current experiments, and outer-loop recurrence as a stable recurrent revision axis that can reorganize the internal trace.

\section{Discussion and Limitations}

Looped X-Cell turns endpoint perturbation prediction into an ordered partial-commitment problem. On the Replogle-Nadig benchmark, this formulation improves endpoint prediction over the fine-tuned X-Cell model across four cellular contexts. The gains are modest, but the component ablations show that they arise primarily from staged global ranking and lookahead supervision rather than from simply adding all rollout modules at once.

The main benefit of this staged computation is that it exposes internal variables that can be tested after training. Reactome enrichment and CORUM recovery probe complementary views of the same learned ordering and compare them with control-expression or feature-permutation baselines where possible. These analyses show that endpoint-trained ranks are not arbitrary routing artifacts, but they do not establish a causal response path or recover true biological time. The rollout should therefore be interpreted as an auditable internal computation whose pathway and protein-complex structure can be measured directly.

Outer-loop recurrence was most useful as a stability and trace-reorganization probe. Feeding predicted expression values back into the model can drift under additional test-time passes, while scorer-latent recurrence with a control-anchored skip remains stable. This suggests that repeated computation in virtual-cell regression benefits from a protected latent state rather than direct iteration through the continuous endpoint space. Current Looped X-Cell still uses a deterministic fixed-budget rollout, with the number of stages and outer-loop passes set in advance. Future work could make the rollout adaptive, model uncertainty over plausible gene orders, and ground the learned trace against time-course data, response intermediates, or physical interaction constraints.

\section{Reproducibility Statement}

The method is specified in Section~\ref{sec:overview}--\ref{sec:interpreting_rollouts}, with model initialization and inherited X-Cell losses described in Appendix~\ref{app:model_init} and~\ref{app:model_losses}. The Replogle-Nadig benchmark uses five training seeds $\{0,1,2,3,42\}$; HepG2 component ablations use three seeds per intermediate variant. Dataset splits, \texttt{cell-eval} aggregation, Reactome/CORUM scoring, and recurrence sweeps are detailed in Appendices~\ref{app:datasets}--\ref{app:technical_ablations}.

\section{Ethics Statement}

This work analyzes previously generated perturbation-response datasets
{and a Th17 CITE-seq dataset generated in-house from
commercially obtained, de-identified human peripheral blood mononuclear cells}. {We
introduce no new human-subject recruitment or intervention.} The primary
risks are scientific rather than clinical: learned rollouts can be useful
for interpretation, but they should not be treated as measured biological
time or used for individual-level decision making. We report matched
controls and limitations to reduce overinterpretation of these internal
model traces.

\section*{AI Assistance Statement}

In this work, we used generative AI tools to provide feedback on research methodology and experiments, implement methods, and interpret results. We did not use generative AI tools to generate synthetic data, develop theoretical models or conceptual frameworks, formulate mathematical claims or assist with proofs, propose or refine hypotheses, clean or reformat datasets, or support qualitative or thematic analysis. We additionally used generative AI tools to assist with software implementation and review, literature discovery, citation formatting, consistency checks, and drafting and editing the manuscript. The authors executed the experiments, checked AI-assisted code and analyses against experiment logs and source artifacts, reviewed all AI-assisted text and claims, and take responsibility for the complete submission and final content of this work.

\bibliographystyle{iclr2027_conference}
\bibliography{iclr2027_conference}

\appendix
\setcounter{figure}{0}
\renewcommand{\thefigure}{A\arabic{figure}}
\renewcommand{\theHfigure}{A.\arabic{figure}}
\setcounter{table}{0}
\renewcommand{\thetable}{A\arabic{table}}
\renewcommand{\theHtable}{A.\arabic{table}}

\clearpage
\begingroup
\section{X-Cell Preliminary}
\label{app:x-cell}
We summarize the X-Cell \citep{wang2026xcell} components inherited by Looped X-Cell and distinguish
its original iterative inference procedure from our learned rollout.
X-Cell is a set-level perturbation predictor. Given a set of
control cells $X_c\in\mathbb{R}^{S\times G}$ and a perturbation $p$, it predicts
the perturbed endpoint expression distribution. Here, $S$ is the number of
cells and $G$ the number of genes. The following description concerns the
X-Cell backbone used in this work.

\paragraph{Gene representations and perturbation conditioning.}
For a single cell, let $x\in\mathbb{R}^{G}$ denote the current expression input
and $m\in\{0,1\}^{G}$ indicate which positions contain revealed perturbed
values rather than control values. Each gene is represented by
\begin{equation}
    h_i^{(0)} = E_g(i) + E_v(x_i) + E_m(m_i),
\end{equation}
where $E_g$ is a learned gene-identity embedding, $E_v$ is a continuous-value
MLP encoder, and $E_m$ is a learned mask embedding. A learned CLS token
summarizes each cell. A 12-layer transformer contextualizes the gene tokens,
with gene embeddings and backbone weights initialized from scGPT~\citep{cui2024scgpt}. X-Cell uses cross-attention to inject perturbation-prior tokens $P(p)$~\citep{wang2026xcell}.
The original model combines a learned perturbation-gene identity token with
projected representations from ESM-2~{\citep{lin2023evolutionary}},
STRING~{\citep{hu2025space,szklarczyk2025string}},
GenePT~{\citep{chen2024genept}},
DepMap~{\citep{tsherniak2017defining}}, and
JUMP-Cell Painting~{\citep{weisbart2024cell}}. CLS-mediated cross-cell attention exchanges information within the
cell set. The expression decoder combines each gene representation with its
cell's CLS representation and outputs an expression value for every gene.
Thus, each backbone call predicts a full endpoint profile.

\paragraph{Training and loss function.}
X-Cell trains the backbone to predict perturbed expression from mixtures of
control and measured perturbed values. For a randomly selected gene subset,
the input is
\begin{equation}
    \widetilde{x}=(1-m)\odot x_c+m\odot x^{\star},
\end{equation}
where $x_c$ is the control profile and $x^{\star}$ supplies measured perturbed
values at revealed positions. The reveal fraction is sampled from
$\{0.25,0.50,0.75,1.00\}$, and the model predicts the full perturbed profile.
Its original objectives combine energy-distance-based distribution matching,
contrastive cell-embedding learning, auxiliary expression reconstruction,
perturbation-prior reconstruction, and output regularization. Fine-tuning
additionally uses fold-change concordance and a perturbation-magnitude penalty.
These objectives supervise endpoint expression and its representations;
they do not provide gene-order labels.

\paragraph{Cumulative inference.}
At inference, measured perturbed expression is unavailable. X-Cell starts
from $x^{(0)}=x_c$ and $m^{(0)}=0$, assigns each gene a random rank
$r_i\sim\mathrm{Uniform}(0,1)$, and uses four cumulative reveal thresholds
$a_k\in\{0.25,0.50,0.75,1.00\}$, with $a_0=0$. At step $k$, it computes
\begin{equation}
\begin{aligned}
    \widehat{x}^{(k)}
        &= f_{\theta}(x^{(k-1)},m^{(k-1)},P(p)),\\
    N_k &= \{i:a_{k-1}<r_i\leq a_k\},\\
    x_i^{(k)}
        &= \begin{cases}
            \max\{0,\widehat{x}_i^{(k)}\}, & i\in N_k,\\
            x_i^{(k-1)}, & i\notin N_k,
           \end{cases}
    \qquad m_i^{(k)}=\mathbf{1}\{r_i\leq a_k\}.
\end{aligned}
\end{equation}
Previously accepted values remain fixed in subsequent inputs, and later
predictions are conditioned on this accumulated context. The original
procedure returns the full prediction from the final step. 

\paragraph{Components introduced by Looped X-Cell.}
Looped X-Cell retains the pretrained gene/value encoders, perturbation-prior
conditioning, endpoint decoder, and inherited fine-tuning losses. It learns
which unresolved genes to commit at each stage using a perturbation- and
state-conditioned global scorer, rather than assigning random reveal ranks.
A local scorer orders the selected genes for Mamba execution, with executor
state carried across commitment stages. Lookahead supervision trains each
stage to anticipate genes committed at the next stage; an optional routing
sparsity term regularizes stage selection. When multiple outer passes are
used, control-anchored scorer latents carry information between passes, rather
than feeding the predicted endpoint back as the next expression input. The methodological
addition is therefore a learned, supervised gene rollout with recurrent
execution, extending X-Cell's existing random cumulative refinement.
\endgroup

\section{Datasets and Evaluation Tasks}
\label{app:datasets}




\subsection{Task Setup}

{Given a perturbation identity and expression profiles from non-targeting control cells in the test context, each model predicts the single-cell expression distribution following perturbation. Table~\ref{tab:task_setup} summarizes the fine-tuning data, evaluated split, and held-out unit for each setting. The Replogle--Nadig \citep{replogle2022mapping, nadig2025transcriptome} and Marson \citep{zhu2025genome} datasets are publicly accessible. {We generated the Th17 dataset in-house by profiling primary human Th17 cells from two de-identified human samples with CITE-seq (Appendix~\ref{app:th17_dataset}).} We compute endpoint metrics separately for each held-out perturbation and average them within each context and training seed. Table~\ref{tab:main_benchmark} reports the mean and standard deviation across seeds for each context.}

\begin{table}[H]
\caption{{\textbf{Datasets and evaluation tasks.}
Each row shows the evaluated split and the data the model was fine-tuned
on, grouped by the unit held out at evaluation.
In every setting the evaluated perturbations may appear in
another fine-tuning context or donor, so no setting holds out
perturbation identities across all fine-tuning data.}}
\label{tab:task_setup}
\centering
\footnotesize
\setlength{\tabcolsep}{4pt}
\renewcommand{\arraystretch}{1.15}

\begingroup
\begin{tabularx}{\textwidth}{
    @{}
    >{\raggedright\arraybackslash}p{0.15\textwidth}
    >{\raggedright\arraybackslash}p{0.15\textwidth}
    >{\raggedright\arraybackslash}p{0.15\textwidth}
    >{\raggedright\arraybackslash}X
    rr
    @{}
}
\toprule
\textbf{Held-out setting}
& \textbf{Dataset}
& \textbf{Evaluated on}
& \textbf{Fine-tuned on}
& \shortstack[r]{\textbf{Test}\\\textbf{perts}}
& \shortstack[r]{\textbf{Scored}\\\textbf{genes}} \\
\midrule

\multirow{4}{=}{(Pert, Context) pair}
  & \multirow{4}{=}{Replogle--\allowbreak{}Nadig}
  & HepG2  & Jurkat, K562, RPE1; HepG2 subset & 380 & 1,898 \\
  & & Jurkat & HepG2, K562, RPE1; Jurkat subset & 318 & 1,898 \\
  & & K562   & HepG2, Jurkat, RPE1; K562 subset & 285 & 1,898 \\
  & & RPE1   & HepG2, Jurkat, K562; RPE1 subset & 305 & 1,898 \\

\midrule

\multirow{2}{=}{Donor}
  & Th17 UPR & Donor33 stim & Donor07 stim
  & 257 & 2,639 \\
  & Marson & D3 8\,h stim & D2 8\,h stim
  & 6,997 & 18,130 \\

\bottomrule
\end{tabularx}

\vspace{0.3em}
\begin{minipage}{\textwidth}
\end{minipage}
\endgroup
\end{table}

The interpretability analyses then inspect Looped X-Cell's internal traces for biological organization. Reactome analyses use stage or rank assignments over genes; CORUM analyses cluster perturbations using learned stage, global-rank, or local-rank features.

\subsection{Replogle--Nadig Benchmark Details}

{Our primary endpoint benchmark uses the Replogle--Nadig Perturb-seq essential-gene knockdown screens \citep{replogle2022mapping,nadig2025transcriptome,adduri2026state}. We use the processed release from the STATE authors,\footnote{\url{https://huggingface.co/datasets/arcinstitute/Replogle-Nadig-Preprint/resolve/main/replogle.h5ad}} which contains normalized expression for 643,413 cells across 2,000 highly variable genes. We follow the X-Cell benchmark protocol \citep{wang2026xcell}, which uses 2,000 highly variable genes. The original X-Cell evaluation focused on held-out perturbations in HepG2, using the 380 perturbations held out by the STATE evaluation notebook.\footnote{\url{https://colab.research.google.com/drive/1Ih-KtTEsPqDQnjTh6etVv_f-gRAA86ZN}} Here, we evaluate all four cellular contexts: HepG2, Jurkat, K562, and RPE1.}

{For each test context, models are fine-tuned on training perturbations from the other three contexts and a subset of perturbations from the test context. Each evaluated perturbation was held out within the test context and appeared during fine-tuning in at least one other context. For inference, we use a fixed sample of 32 non-targeting control cells per perturbation. After filtering, the test sets contain 380 distinct perturbation targets in HepG2, 318 in Jurkat, 285 in K562, and 305 in RPE1. Of the 2,000 highly variable genes, 1,898 fall within X-Cell’s protein-coding vocabulary, and are scored in reported metrics (Appendix~\ref{app:metrics}).}

\subsection{Benchmark Models and Evaluation Protocol}

We evaluate Control, Linear, scGPT, scDFM, CellGemma, X-Cell, and Looped X-Cell on the same
Replogle--Nadig test splits. For each cellular context, we select
perturbations from the annotated test split and pool quality-filtered
non-targeting control cells from the same cell line. All methods are
scored against the same 32 observed cells per test perturbation, using
the same fixed reference-control profiles, the same 1,898 genes, and
\texttt{cell-eval} version~0.6.4. For models fine-tuned in this study,
each test perturbation is held out within the evaluation context and
appears during fine-tuning in at least one other context. This
fine-tuning holdout does not establish whether test targets or response
profiles appeared in upstream model training, including CellGemma's;
we have not verified that overlap.

We evaluate scGPT, scDFM, X-Cell, and Looped X-Cell across five training
seeds, $\{0,1,2,3,42\}$. X-Cell and Looped X-Cell start from the same
pretrained X-Cell checkpoint, scGPT starts from a separate checkpoint
pretrained on the same corpus, and scDFM is trained from random
initialization. For each of these inference runs, we load the seed-specific checkpoint.
CellGemma uses the officially released checkpoint%
\footnote{\url{https://huggingface.co/google/cellgemma-e4b}}
without additional fitting in this benchmark. The prompt construction follows the steps in ~\citep{wang2026cellgemma}. Its \texttt{Source}
field lists up to 1,000 genes in the control
profile $\mathbf{ctrl}_c$, ordered from highest to lowest expression.
Its \texttt{Mean Global prediction} field applies the same selection
and ordering to the baseline
$\mathbf{b}_c=\max(0,\mathbf{ctrl}_c+
\bar{\boldsymbol{\Delta}}_{\mathrm{global}})$, where
$\bar{\boldsymbol{\Delta}}_{\mathrm{global}}$ is the dataset-wide mean
perturbation shift. Both lists are formed within the shared
1,898-gene panel. The global baseline is a reference for predicting
the residual response; it is not the observed response to the test
perturbation.

\providecolor{ablationblue}{RGB}{0,0,0}
\providecommand{\benchmethod}[1]{\textcolor{ablationblue}{\textbf{#1}}}

\begin{table}[h]
\centering
\begingroup
\hypersetup{
    citecolor=ablationblue,
    urlcolor=ablationblue,
    linkcolor=ablationblue
}

\caption{\textcolor{ablationblue}{%
\textbf{Training and inference settings for the Replogle--Nadig benchmark.}
Learning rates and training budgets were fixed across cellular contexts
for each method. Links point to the upstream repositories.}}
\label{tab:benchmark_methods}

\footnotesize
\setlength{\tabcolsep}{4pt}
\renewcommand{\arraystretch}{1.12}

\begin{tabularx}{\linewidth}{
    @{}
    >{\raggedright\arraybackslash}p{0.16\linewidth}
    >{\raggedright\arraybackslash}p{0.18\linewidth}
    >{\raggedright\arraybackslash}p{0.15\linewidth}
    >{\raggedright\arraybackslash}p{0.17\linewidth}
    >{\raggedright\arraybackslash}X
    @{}
}
\toprule
\textbf{Method}
& \textbf{Upstream license}
& \textbf{Optimizer and base LR}
& \textbf{Training budget}
& \textbf{Inference} \\
\midrule

\benchmethod{Control}
& --
& --
& No fitting
& Reference control cells \\

\benchmethod{Linear}
& --
& --
& No fitting
& Cross-context mean effect transfer \\

\addlinespace[2pt]
\href{https://github.com/bowang-lab/scGPT}{\benchmethod{scGPT}}
\citep{cui2024scgpt}
& MIT
& AdamW, $5\times10^{-5}$
& 10 fine-tuning epochs
& Single pass \\

\href{https://github.com/AI4Science-WestlakeU/scDFM}{\benchmethod{scDFM}}
\citep{yu2026scdfm}
& MIT
& Adam, $5\times10^{-5}$
& 200,000 updates, batch size 48
& 20 RK4 integration steps \\

\href{https://huggingface.co/google/cellgemma-e4b}{\benchmethod{CellGemma}}
\citep{wang2026cellgemma}
& Apache 2.0
& --
& No fitting
& Single Pass \\

\href{https://github.com/Xaira-Therapeutics/X-Cell}{\benchmethod{X-Cell}}
\citep{wang2026xcell}
& CC BY-NC-SA 4.0
& AdamW, $3\times10^{-4}$
& 20 fine-tuning epochs
& Cumulative inference \\

\benchmethod{Looped X-Cell}
& CC BY-NC-SA 4.0 (X-Cell parent)\textsuperscript{\(\dagger\)}
& AdamW, $3\times10^{-4}$
& 20 fine-tuning epochs
& Four inner stages, one outer pass, lookahead multiplier 2 \\

\midrule
\multicolumn{5}{@{}l}{\textit{Methods not evaluated in this benchmark}} \\
\addlinespace[2pt]

\href{https://github.com/ArcInstitute/state}{\benchmethod{STATE}}
\citep{adduri2026state}
& \multicolumn{4}{>{\raggedright\arraybackslash}p{\dimexpr0.84\linewidth-2\tabcolsep\relax}@{}}{%
  CC BY-NC-SA 4.0 for code, with separate non-commercial terms
  for weights and outputs} \\

\href{https://github.com/ArcInstitute/stack}{\benchmethod{STACK}}
\citep{dong2026stack}
& \multicolumn{4}{>{\raggedright\arraybackslash}p{\dimexpr0.84\linewidth-2\tabcolsep\relax}@{}}{%
  CC BY-NC-SA 4.0 for code, with separate non-commercial terms
  for weights and outputs} \\

\href{https://github.com/valence-labs/TxPert}{\benchmethod{TxPert}}
\citep{wenkel2026txpert}
& \multicolumn{4}{>{\raggedright\arraybackslash}p{\dimexpr0.84\linewidth-2\tabcolsep\relax}@{}}{%
  Recursion Non-Commercial End User License Agreement,
  including the public-data release} \\

\bottomrule
\end{tabularx}

\vspace{0.3em}
\begin{minipage}{\linewidth}
\raggedright\footnotesize
\textsuperscript{\(\dagger\)}The Looped X-Cell license entry refers only to the upstream X-Cell parent.
\end{minipage}

\endgroup
\end{table}

\paragraph{Control.}
For every perturbation, Control returns the same reference-control cells
without fitting or resampling. We therefore report a single value for
each defined metric. To compute Pearson~$\Delta$, we subtract the mean
reference-control profile from both the predicted and observed mean
expression profiles, then correlate the resulting changes across genes.
For Control, the predicted change is zero for every gene, so
Pearson~$\Delta$ is undefined.

\paragraph{Linear.}
For each test perturbation, Linear estimates its mean expression change
in each available source context using 32 sampled perturbed cells and
512 non-targeting control cells. We average these changes across source
contexts, add the resulting shift to each target-context control profile,
and clip negative expression values to zero. The source pool includes
all quality-filtered measurements from the other contexts, regardless of
their split assignment (\texttt{source\_split=any}). We repeat the
calculation with five seeds for sampling perturbed cells and keep
source-control sampling fixed at seed~42. The standard deviation for
Linear therefore measures variability from sampling the source
perturbation cells.

\paragraph{Scope of the comparison.}
The benchmark evaluates predictions at single-cell resolution. LPM
\citep{miladinovic2025silico} predicts pseudobulk expression profiles
and falls outside this comparison. We also did not evaluate STATE, STACK,
or TxPert. Table~\ref{tab:benchmark_methods} lists the terms of their
public releases. Our performance comparisons are limited to the methods listed in Table 1.

\subsection{Evaluation Metrics}
\label{app:metrics}

Endpoint prediction metrics are computed with \texttt{cell-eval}, the perturbation-prediction evaluation suite introduced with STATE \citep{adduri2026state}. For each held-out perturbation, predicted and measured perturbed expression distributions are compared relative to matched non-targeting controls. Metrics are averaged over held-out perturbations within each run. For learned models, benchmark tables report the mean and standard deviation of these run-level aggregates across training seeds. Higher is better for all metrics except MAE.

{Predictions are made per cell and aggregated to pseudobulk profiles for MAE, Pearson $\Delta$, and centroid accuracy. For a held-out perturbation $p$, let $\hat{x}_p, x^{\star}_p \in \mathbb{R}^{G}$ be the predicted and measured pseudobulk profiles. Let $x^{\mathrm{ctrl}}_{\mathrm{pred}}$ and $x^{\mathrm{ctrl}}_{\mathrm{real}}$ denote the mean non-targeting control profiles in the predicted and measured inputs, respectively. The corresponding perturbation effects are
\begin{equation}
\hat{\Delta}_{p} = \hat{x}_{p} - x^{\mathrm{ctrl}}_{\mathrm{pred}},
\qquad
\Delta^{\star}_{p} = x^{\star}_{p} - x^{\mathrm{ctrl}}_{\mathrm{real}}.
\end{equation}
$\mathcal{P}$ denotes the held-out perturbations in the context, $\mathcal{D}(p)$ the genes called differentially expressed in the measurement (FDR $< 0.05$), and $\mathcal{G}_{\mathrm{DE}}(p)$ the genes in $\mathcal{D}(p)$ with a corresponding entry in the predicted differential-expression results.}

\textbf{MAE.} Mean absolute error between predicted and measured expression values.
{%
\begin{equation}
\mathrm{MAE}(p) = \frac{1}{G}\sum_{g=1}^{G}\bigl\lvert \hat{x}_{p,g} - x^{\star}_{p,g} \bigr\rvert .
\end{equation}}

{\textbf{Pearson $\Delta$.} Pearson correlation across genes between predicted and measured changes in mean expression relative to their respective non-targeting controls.
\begin{equation}
\mathrm{Pearson}\,\Delta(p) =
\frac{\sum_{g}\bigl(\hat{\Delta}_{p,g}-\bar{\hat{\Delta}}_{p}\bigr)\bigl(\Delta^{\star}_{p,g}-\bar{\Delta}^{\star}_{p}\bigr)}
     {\sqrt{\sum_{g}\bigl(\hat{\Delta}_{p,g}-\bar{\hat{\Delta}}_{p}\bigr)^{2}}\;
      \sqrt{\sum_{g}\bigl(\Delta^{\star}_{p,g}-\bar{\Delta}^{\star}_{p}\bigr)^{2}}} .
\end{equation}}

\textbf{Overlap@N.} Fractional overlap between the predicted and measured top-$N$ differentially expressed genes, with $N$ set by the number of measured differentially expressed genes for that perturbation.
{%
\begin{equation}
\mathrm{Overlap@}N(p) =
\frac{\bigl\lvert \mathcal{T}^{\mathrm{pred}}_{N}(p) \cap \mathcal{T}^{\star}_{N}(p) \bigr\rvert}{N} .
\end{equation}
The score is zero when $N=0$.}

\textbf{DE direction agreement.} Agreement between predicted and measured up- or down-regulation direction over {measured differentially expressed genes with a corresponding prediction.
\begin{equation}
\mathrm{DEdir}(p) =
\frac{1}{\lvert \mathcal{G}_{\mathrm{DE}}(p) \rvert}
\sum_{g \in \mathcal{G}_{\mathrm{DE}}(p)}
\mathbf{1}\bigl[ \operatorname{sign}(\widehat{\mathrm{lfc}}_{p,g}) = \operatorname{sign}(\mathrm{lfc}^{\star}_{p,g}) \bigr] .
\end{equation}}

\textbf{DE LFC.} Spearman correlation between predicted and measured log-fold changes over measured differentially expressed genes {with a corresponding prediction.
\begin{equation}
\mathrm{DE\,LFC}(p) =
\rho_{\mathrm{rank}}\bigl(\widehat{\mathrm{lfc}}_{p,\mathcal{G}_{\mathrm{DE}}(p)},\;
\mathrm{lfc}^{\star}_{p,\mathcal{G}_{\mathrm{DE}}(p)}\bigr) .
\end{equation}}

\textbf{Centroid accuracy} {\citep{vinas2026systema}.} L2 discrimination score from \texttt{cell-eval} {\citep{adduri2026state}. For each perturbation $p$, measured effects are sorted by increasing L2 distance from the predicted effect $\hat{\Delta}_p$. By default, the distance calculation excludes the target gene of $p$ when its name matches a feature in the scored panel. Let $r_p$ be the zero-based position of the matched measured effect $\Delta^{\star}_p$ in the sorted list. The score is
\begin{equation}
\mathrm{CentroidAcc}(p) = 1 - \frac{r_p}{\lvert \mathcal{P} \rvert} .
\end{equation}}

\subsection{Model Initialization and Fine-Tuning} \label{app:model_init}




{We initialize Looped X-Cell from a pretrained X-Cell checkpoint \citep{wang2026xcell}. X-Cell was initialized with scGPT encoder weights and then trained on four X-Atlas/Pisces genome-wide CRISPRi Perturb-seq screens in HCT116, HEK293T, HepG2, and iPSC. The training and evaluation sets comprised more than 10 million cells and approximately 37,000 perturbation--context combinations.}

For the Replogle--Nadig benchmark, X-Cell and Looped X-Cell are fine-tuned from the same {four-screen checkpoint from epoch 10 described in Figure~3A of \citet{wang2026xcell}}. Looped X-Cell adds {global and local gene scorers, a Mamba executor, and staged commitment} during fine-tuning. {For the main benchmark, Looped X-Cell uses four inner-loop stages and a single outer pass (Table~\ref{tab:main_benchmark}). We evaluate outer-loop recurrence separately.}

For the Th17 and Marson {cross-donor analyses, we start from an X-Cell checkpoint fine-tuned on the genome-wide CRISPRi screen in resting Jurkat cells, as described in Section~2.4 of \citet{wang2026xcell}. For the main Th17 pathway analysis, we use the epoch-20 checkpoint during fine-tuning. For Marson D2-to-D3 transfer after 8 hours of stimulation, we use the epoch-10 checkpoint because of the larger size of the Marson screen.}

\subsection{X-Cell Backbone and Loss Terms}
\label{app:model_losses}

{Section~\ref{sec:overview} outlines the X-Cell architecture, and Appendix~\ref{app:x-cell} describes the backbone, tokenization, cross-attention mechanism, and endpoint decoder inherited by Looped X-Cell. Here we describe the loss terms shared by both models and those added for the staged rollout.}

The inherited term $\mathcal{L}_{\mathrm{XCell}}$ includes endpoint expression reconstruction and the auxiliary losses used in X-Cell fine-tuning, including masked-value/token losses, MMD-style distribution matching, fold-change consistency, and delta/differential-expression penalties. These inherited terms are held fixed between X-Cell and Looped X-Cell in the main benchmark. The rollout-specific objective adds lookahead supervision and, when enabled, an L1 sparsity penalty on differentiable stage-selection weights. Let $a_{t,k,i} \in [0,1]$ denote the soft routing weight for gene $i$ at outer-loop pass $t$ and inner-loop stage $k$ before hard commitment. We use
\begin{equation}
    \mathcal{L}_{\mathrm{sparse}}
    =
    \frac{1}{Z_a}
    \sum_{t,k,i} |a_{t,k,i}|,
\end{equation}
where $Z_a$ normalizes over active routing weights. This term discourages diffuse stage assignments. The selected Replogle-Nadig setting uses sparsity weight 0.05; the Th17 pathway runs use a linear schedule for this term.

\section{Biological Interpretability Analyses}
\label{app:bio_extra}

{We analyzed Reactome pathway enrichment across rollout stages in the Replogle--Nadig few-shot predictions and the Th17 and Marson cross-donor predictions. For Replogle--Nadig, we also compared the learned stages with gene rankings based on mean expression or variance in control cells. The CORUM analysis evaluated protein-complex recovery from clusters of perturbations in Replogle--Nadig and Marson.}



\subsection{Biological Validation Datasets}

\subsubsection{Th17 UPR cross-donor prediction}
\label{app:th17_dataset}

Primary human Th17 cells from two de-identified human samples were isolated from peripheral blood mononuclear cells by magnetic separation, activated, and transduced with lentivirus to deliver dCas9-KRAB and the sgRNA library. After seven days of culture, cells from both donors were split into resting and stimulated conditions, the stimulated condition was re-dosed with activation reagent, and cells were harvested 48 hours after reactivation for CITE-seq profiling with 10x Genomics Flex v2.

Gene-expression and guide-capture libraries were processed with Cell Ranger \texttt{multi} v10.0.0. Per-sample RNA matrices, guide assignments, and cell-level QC flags were loaded with Scanpy. Across both donors and stimulation conditions, the full dataset comprised 539,172 cells and 18,135 genes. RNA counts were normalized to 10,000 counts per cell and transformed as $\log_2(x+1)$.

We fine-tuned the model on stimulated Donor07 cells and evaluated it on stimulated Donor33 cells. The RNA modeling subset unions donor-specific highly variable genes with 917 pre-selected Crohn's disease-relevant genes, yielding 2,639 RNA entries after cleaning and deduplication. The Crohn's gene enrichment broadens the Th17 feature space but is not used as pathway or endpoint supervision.


A cell is eligible if it passes guide-assignment and count QC and has a nonempty \texttt{gene\_target}; non-targeting controls are retained as controls, and targeting perturbations are retained only if at least 25 eligible cells remain for that donor.

\subsubsection{Marson D2-to-D3 Stim8hr transfer}
\label{app:marson_dataset}

We use the Marson primary T-cell Perturb-seq screen as a larger external transfer setting for Reactome and CORUM analysis \citep{zhu2025genome}. Perturbations with detectable transcriptomic effects were identified with the binary classifier used by X-Cell \citep{wang2026xcell}. The analysis highlighted here trains on donor D2 under the 8-hour stimulation condition and evaluates on donor D3 under the same stimulation condition; the current feature space contains 18,130 gene-expression features.

D2 Stim8hr contains 3.03M cells before split filtering and 1.82M cells in the train split. D3 Stim8hr contains 2.48M cells before split filtering and 1.45M cells in the train/evaluation split. Cells are retained when they pass count-based and guide-assignment QC, and targeting perturbations are retained for model fitting and evaluation only when at least 25 eligible cells pass these filters. The reported D3 Stim8hr external-transfer analyses use 6,997 held-out perturbations after QC and minimum-cell filtering, with exported inference and rank artifacts sampling 32 cells per perturbation.

\subsection{Reactome and CORUM Analysis Details} \label{app:reactome_corum}

\paragraph{Reactome over-representation analysis.} For each held-out perturbation and learned inner-loop stage, we take the top-ranked genes assigned to that stage and run a hypergeometric over-representation test against Reactome terms \citep{ragueneau2026reactome}. The reported manuscript bubble plots use top-500 stage genes unless otherwise indicated by the output directory name. The background universe is taken from the control-cell feature space when available, otherwise from the genes appearing in the rollout. Ensembl IDs are mapped to symbols before enrichment when symbol columns are not already present. We retain Reactome terms with gene-set size between 10 and 500 and at least three overlapping genes; $p$-values are Benjamini--Hochberg corrected within each perturbation-stage query. Reported bubble plots and tables use FDR $\leq 0.05$. Bubble size is the number of held-out perturbations for which a term is recovered in a stage, and color is $-\log_{10}$ median FDR over those perturbations.

\paragraph{CORUM clustering.}
CORUM analyses use human protein-complex annotations from CORUM 5.3 \citep{steinkamp2025corum}. Perturbations are represented by one of three internal views: the stage view encodes the committed stage for each gene, the global-rank view encodes normalized rollout rank, and the local-rank view uses reranked genes within fixed global stage buckets using local-scorer order. For each view, perturbation feature matrices are clustered with a Scanpy nearest-neighbor graph using 10 neighbors, cosine distance, no PCA, and Leiden clustering with random seed 0. Replogle-Nadig four-context analyses use Leiden resolution 1.2. The Marson D3 Stim8hr analysis uses resolution 5.0, because the genome-scale perturbation set is much larger and requires a more granular partition to avoid coarse clusters approaching random recovery ceilings. With these settings, the Replogle-Nadig analyses produce 9--11 clusters per context/view, with mean cluster size 26--38 perturbations. The Marson analysis produces 47--51 clusters across the three internal views, with mean cluster size 137--149 perturbations.

\paragraph{Module recovery.}
For each perturbation cluster, we test overlap between clustered perturbation targets and each CORUM complex using a hypergeometric test over the perturbation-target universe. Complexes require at least two recovered members, and cluster-complex enrichments are filtered at Benjamini--Hochberg FDR $\leq 0.05$. Module-level recovery counts significant co-clustered CORUM member sets, collapsing rows that recover the same overlapping target set even if that set is annotated by multiple CORUM complexes.

\paragraph{Edge recovery and random baselines.}
For edge-level recovery, we enumerate all unordered pairs of perturbation targets that belong to the same CORUM complex and count how many such pairs fall in the same perturbation cluster. Matched random baselines are generated separately for each internal view by shuffling feature values across gene columns within each perturbation row, rerunning nearest-neighbor graph construction, Leiden clustering, and CORUM scoring. The paper figures use 100 feature permutations with seed 0. Baseline bars show the permutation mean with $\pm 1$ s.d.; empirical $p$-values use $(1 + \#\{\mathrm{random} \geq \mathrm{observed}\})/(1+n_{\mathrm{perm}})$, and fold-change scores are computed as observed recovery divided by the matched random mean.

\section{Technical Ablations and Recurrence Comparisons}
\label{app:technical_ablations}

This appendix separates the looped compute-axis analyses into inner-loop resolution, outer-loop implementation choices, and test-time recurrence stability. These comparisons use the HepG2 setting to isolate how the staged rollout behaves when compute is added within a pass versus through repeated outer-loop passes. We distinguish \emph{train-time implementation probing} from \emph{test-time scaling}. In train-time implementation probing, each outer-loop variant is trained and evaluated with the same number of outer-loop passes, so the comparison asks which recurrence mechanism is learnable under matched training and evaluation depth. In test-time scaling, a checkpoint trained at $T=2$ is evaluated with larger inference-time $T$ without further training, so the comparison asks whether additional recurrent passes remain stable or accumulate drift.

Table~\ref{tab:inner_loop_resolution_hepg2} reports the inner-loop resolution comparison, which asks whether the number of learned gene-commit stages matters when the model is otherwise a single outer-loop predictor. Increasing $K$ improves most endpoint metrics through $K=8$, suggesting that the benefit is not only recurrence but also a finer decomposition of the endpoint prediction.

\begin{table*}[h]
\caption{\textbf{HepG2 inner-loop resolution comparison.}
All models use one outer loop ($T=1$) and vary the number of inner-loop stages ($K$), matching the inner-loop axis in Figure~\ref{fig5:scaling_latent_scorer}. Metrics are computed on the same HepG2 held-out perturbation split. Lower is better for MAE; higher is better for all other metrics.}
\vspace{0.5em}
\label{tab:inner_loop_resolution_hepg2}
\centering
\footnotesize
\setlength{\tabcolsep}{4pt}
\renewcommand{\arraystretch}{1.08}
\resizebox{\textwidth}{!}{%
\begin{tabular}{llcccccc}
\toprule
\textbf{Variant} & \textbf{\boldmath$K$} & \textbf{MAE $\downarrow$} & \textbf{Pearson $\Delta$ $\uparrow$} & \textbf{Overlap@N $\uparrow$} & \textbf{DE Dir. $\uparrow$} & \textbf{DE LFC $\uparrow$} & \textbf{Centroid Acc. $\uparrow$} \\
\midrule
\multirow{3}{*}{1-outer-loop baseline}
& 2 & 0.0626 & 0.6783 & 0.3831 & 0.9616 & 0.8914 & 0.8505 \\
& 4 & 0.0618 & 0.6840 & 0.3754 & 0.9638 & 0.8915 & \textbf{0.8617} \\
& 8 & \textbf{0.0605} & \textbf{0.6860} & \textbf{0.3872} & \textbf{0.9642} & \textbf{0.8945} & 0.8428 \\
\bottomrule
\end{tabular}}
\end{table*}

Table~\ref{tab:outer_loop_impl_hepg2} reports the outer-loop implementation comparison, which asks what state should be carried from one full rollout pass to the next. The variants differ only in the object passed from outer-loop pass 1 into pass 2. \emph{Transformer latent} carries the backbone hidden representation produced by the first pass into the second pass. \emph{Scorer latent} carries the latent state used by the global stage scorer, so recurrence changes the next pass's gene-ranking computation without directly overwriting expression values. \emph{Value carry-forward} instead uses the predicted expression state from the first pass as the input expression state for the second pass, closest to iterated endpoint refinement. The skip variants mix the carried state with the fresh control-anchored state using a learnable coefficient $\alpha$, so recurrence is residual rather than a full replacement of the next-pass state. Value carry-forward gives the lowest MAE among non-skip variants but degrades several differential-expression metrics. Scorer-latent recurrence better preserves Pearson delta, Overlap@N, DE direction, and DE LFC, motivating the scorer-latent + skip setting used for the main compute-axis analysis.

\begin{table*}[h]
\caption{\textbf{Outer-loop implementation comparison on HepG2.}
All variants use 4 inner-loop stages ($K=4$). The single-pass row is the no-recurrence baseline; all other variants use 2 outer loops. The underlined $T$ indicates the number of outer loops used for both training and evaluation of each model. Rows compare which state is passed from the first outer loop to the second, including transformer latent, scorer latent, or predicted expression values (value carry-forward). The final block adds a learnable skip coefficient $\alpha$. We use the scorer-latent + skip ($\alpha$) setting for the compute-axis analysis in Figure~\ref{fig5:scaling_latent_scorer}.}
\vspace{0.5em}
\label{tab:outer_loop_impl_hepg2}
\centering
\footnotesize
\setlength{\tabcolsep}{4pt}
\renewcommand{\arraystretch}{1.08}
\resizebox{\textwidth}{!}{%
\begin{tabular}{llcccccc}
\toprule
\textbf{Outer-loop Variant} & \textbf{\boldmath$T$} & \textbf{MAE $\downarrow$} & \textbf{Pearson $\Delta$ $\uparrow$} & \textbf{Overlap@N $\uparrow$} & \textbf{DE Dir. $\uparrow$} & \textbf{DE LFC $\uparrow$} & \textbf{Centroid Acc. $\uparrow$} \\
\midrule
1-outer-loop baseline & \underline{1} & 0.0618 & 0.6840 & 0.3754 & 0.9638 & 0.8915 & 0.8617 \\
\midrule
Transformer latent & \underline{2} & 0.0640 & \textbf{0.6760} & 0.3589 & 0.9604 & 0.8888 & 0.8539 \\
Scorer latent & \underline{2} & 0.0615 & 0.6730 & \textbf{0.3637} & \textbf{0.9604} & \textbf{0.8926} & 0.8455 \\
Value carry-forward & \underline{2} & \textbf{0.0600} & 0.6665 & 0.3607 & 0.9558 & 0.8869 & \textbf{0.8604} \\
\midrule
Value carry-forward + skip ($\alpha$) & \underline{2} & \textbf{0.0601} & 0.6644 & 0.3589 & 0.9552 & 0.8875 & \textbf{0.8598} \\
\textbf{Scorer latent + skip ($\alpha$)} & \underline{2} & 0.0609 & \textbf{0.6847} & \textbf{0.3732} & \textbf{0.9636} & \textbf{0.8920} & 0.8551 \\
\bottomrule
\end{tabular}}
\end{table*}

Table~\ref{tab:test_time_scaling_hepg2} reports the test-time recurrence comparison, which fixes trained two-outer-loop checkpoints and repeatedly applies additional outer-loop passes at inference time. This separates endpoint performance at the trained depth from stability under extra recurrence. Value carry-forward accumulates error as $T$ increases, while scorer-latent recurrence remains nearly invariant through $T=16$.

\begin{table*}[h]
\caption{\textbf{HepG2 test-time outer-loop stability.}
Models are trained with 2 outer loops (underlined) and evaluated with $T=2,4,8,16$ outer loops at inference time. The value carry-forward and scorer-latent variants correspond to settings in Table~\ref{tab:outer_loop_impl_hepg2}. Lower is better for MAE; higher is better for all other metrics.}
\vspace{0.5em}
\label{tab:test_time_scaling_hepg2}
\centering
\footnotesize
\setlength{\tabcolsep}{4pt}
\renewcommand{\arraystretch}{1.08}
\resizebox{\textwidth}{!}{%
\begin{tabular}{llcccccc}
\toprule
\textbf{Outer-loop Variant} & \textbf{\boldmath$T$} & \textbf{MAE $\downarrow$} & \textbf{Pearson $\Delta$ $\uparrow$} & \textbf{Overlap@N $\uparrow$} & \textbf{DE Dir. $\uparrow$} & \textbf{DE LFC $\uparrow$} & \textbf{Centroid Acc. $\uparrow$} \\
\midrule
\multirow{4}{*}{Value carry-forward + skip ($\alpha$)}
& \underline{2} & 0.0601 & 0.6644 & 0.3589 & 0.9552 & 0.8875 & 0.8598 \\
& 4  & 0.0636 & 0.6450 & 0.3538 & 0.9530 & 0.8786 & 0.8668 \\
& 8  & 0.0703 & 0.5925 & 0.3416 & 0.9381 & 0.8638 & 0.8615 \\
& 16 & 0.0901 & 0.4675 & 0.3178 & 0.8996 & 0.8273 & 0.8279 \\
\midrule
\multirow{4}{*}{\textbf{Scorer latent + skip ($\alpha$)}}
& \underline{2} & 0.0609 & 0.6847 & 0.3732 & 0.9636 & 0.8920 & 0.8551 \\
& 4  & 0.0609 & 0.6840 & 0.3728 & 0.9623 & 0.8908 & 0.8547 \\
& 8  & 0.0609 & 0.6840 & 0.3733 & 0.9624 & 0.8910 & 0.8550 \\
& 16 & 0.0609 & 0.6841 & 0.3727 & 0.9622 & 0.8905 & 0.8550 \\
\bottomrule
\end{tabular}}
\end{table*}

\clearpage
\begin{table*}[h]
\caption{\textbf{Context-relevant Reactome terms recovered by learned Replogle-Nadig stages and control-expression baselines.}
Rows are restricted to curated context-relevant Reactome terms recovered at FDR $\leq 0.05$ by at least one analysis. Control baselines rank genes by control-cell pseudobulk mean expression or control-cell variance, split each ranking into four equal-size control-rank bins, and run the same Reactome over-representation analysis. Entries indicate the learned inner-loop stage (1--4) or matched control-rank bin (1--4) in which the term is recovered; -- indicates that the term is not recovered by that source.}
\vspace{0.5em}
\label{tab:replogle_context_reactome_control}
\centering
\footnotesize
\setlength{\tabcolsep}{3pt}
\renewcommand{\arraystretch}{1.08}
\resizebox{\textwidth}{!}{%
\begin{tabular}{llccc}
\toprule
\textbf{Context} & \textbf{Reactome term} & \textbf{Learned rollout} & \textbf{Control mean} & \textbf{Control variance} \\
\midrule
\multirow{6}{*}{HepG2} & Metabolism of amino acids and derivatives & 4 & 1 & -- \\
 & Metabolism of proteins & 4 & -- & -- \\
 & Cholesterol biosynthesis & 2 & -- & 1 \\
 & Metabolism of steroids & 2 & -- & 1 \\
 & Activation of gene expression by SREBF (SREBP) & -- & -- & 1 \\
 & Regulation of cholesterol biosynthesis by SREBP (SREBF) & -- & -- & 1 \\
\midrule
\multirow{8}{*}{Jurkat} & Innate Immune System & 1 & -- & -- \\
 & Immune System & 1 & -- & -- \\
 & Cytokine Signaling in Immune system & 1 & -- & -- \\
 & MHC class II antigen presentation & 4 & -- & -- \\
 & Adaptive Immune System & 4 & -- & -- \\
 & Signaling by Interleukins & 4 & -- & -- \\
 & Interleukin-12 signaling & 4 & -- & -- \\
 & Class I MHC mediated antigen processing \& presentation & 4 & -- & -- \\
\midrule
K562 & Cell Cycle & 4 & -- & 1 \\
\midrule
\multirow{4}{*}{RPE1} & Cell Cycle, Mitotic & 1 & -- & 1 \\
 & Cell Cycle & 1 & -- & 1 \\
 & M Phase & 1 & -- & 1 \\
 & DNA Repair & 1 & -- & -- \\
\bottomrule
\end{tabular}}
\end{table*}


\vspace{1.5em}

\begin{table*}[h]
\caption{{\textbf{Cross-donor endpoint prediction with Looped X-Cell and linear effect transfer.}
We evaluate D2-to-D3 transfer in Marson after 8 hours of stimulation and Donor07-to-Donor33 transfer in Th17. For each perturbation, the linear baseline adds the mean expression change observed in the source donor to the target donor's control profile. Bold indicates the better value for each metric within
each dataset.}}
\label{tab:cross_donor_transfer}
\vspace{0.5em}
\centering
\footnotesize
\setlength{\tabcolsep}{3pt}
\renewcommand{\arraystretch}{1.08}
{%
\begin{tabular}{llcc}
\toprule
\textbf{Dataset} & \textbf{Model} & \textbf{Pearson $\Delta$ $\uparrow$} & \textbf{MAE $\downarrow$} \\
\midrule
\multirow{2}{*}{Marson D3 8 hr}
& Linear        & 0.0202          & \textbf{0.0769} \\
& Looped X-Cell & \textbf{0.2009} & 0.0914          \\
\midrule
\multirow{2}{*}{Th17}
& Linear        & 0.1303          & \textbf{0.0539} \\
& Looped X-Cell & \textbf{0.3075} & 0.0608          \\
\bottomrule
\end{tabular}%
}
\end{table*}

\vspace{1.5em}

\begin{table*}[h]
\caption{
\textbf{CORUM recovery after removing external prior inputs.}
Same Looped X-Cell checkpoint on Replogle--Nadig HepG2 (seed 42; 380
held-out perturbations); the gene-embedding-only condition drops external
prior tokens at inference.
Entries are recovered counts, with enrichment over 100 matched shuffles
in bold; all exceed their shuffled controls ($p=1/101$).
}
\label{tab:corum_prior_input_ablation}
\vspace{0.5em}
\centering
\footnotesize
\setlength{\tabcolsep}{3pt}
\renewcommand{\arraystretch}{1.08}
\begin{tabular}{llccc}
\toprule
\textbf{Metric} & \textbf{Inputs}
& \textbf{Stage} & \textbf{Global rank} & \textbf{Local rank} \\
\midrule
Modules
& Full priors
& 30 (\textbf{4.82$\times$})
& 27 (\textbf{4.42$\times$})
& 30 (\textbf{5.10$\times$}) \\
& Gene embedding only
& 18 (\textbf{2.97$\times$})
& 18 (\textbf{3.06$\times$})
& 19 (\textbf{3.20$\times$}) \\
\midrule
Edge pairs
& Full priors
& 57 (\textbf{8.53$\times$})
& 54 (\textbf{7.95$\times$})
& 56 (\textbf{9.05$\times$}) \\
& Gene embedding only
& 32 (\textbf{4.89$\times$})
& 33 (\textbf{5.29$\times$})
& 38 (\textbf{5.97$\times$}) \\
\bottomrule
\end{tabular}
\end{table*}

\clearpage
\begin{figure}[H]
    \centering
    \begin{tikzpicture}
        \node[inner sep=0pt] (img) {%
            \includegraphics[
                width=0.95\linewidth,
                trim=0 2in 14in 0,
                clip
            ]{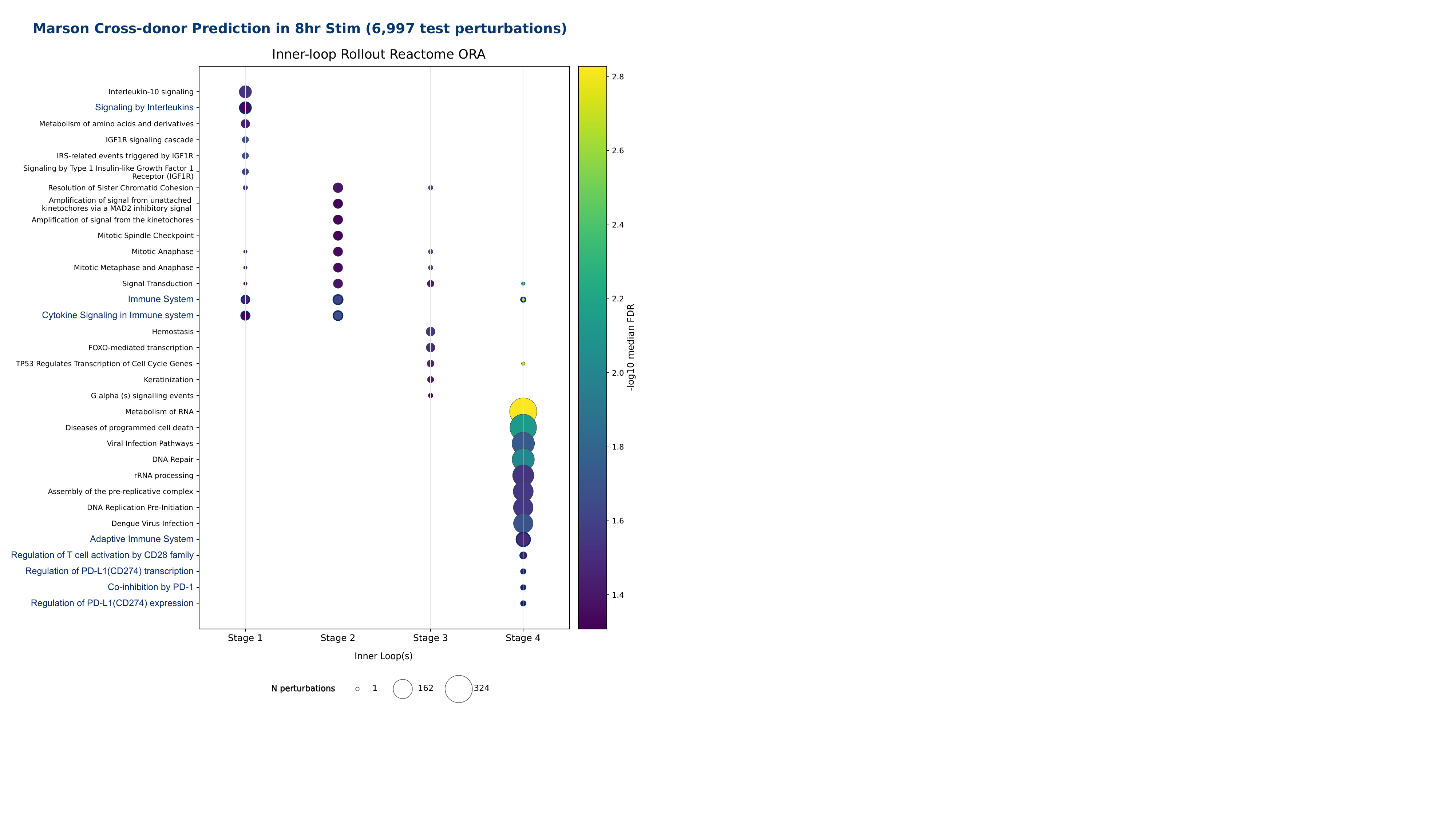}%
        };
        \draw[white, line width=2pt] (img.south west) rectangle (img.north east);
    \end{tikzpicture}
    \caption{\textbf{Reactome enrichment across learned inner-loop stages in Marson genome-scale prediction.}
    As an external-dataset check, we repeat the Reactome stage-enrichment analysis on Marson D2-to-D3 8-hour stimulation transfer with 6,997 held-out perturbations. Bubbles show Reactome terms recovered at FDR $\leq 0.05$ from genes within each learned inner-loop stage; bubble size denotes the number of perturbations supporting the term, and color denotes $-\log_{10}$ median FDR. The rollout recovers immune signaling, antigen-presentation, cell-cycle, RNA-processing, and adaptive immune programs across stages.}
    \label{fig:supp_marson_reactome}
\end{figure}


\clearpage
\begin{figure}[H]
    \centering
    \begin{tikzpicture}
        \node[inner sep=0pt] (img) {%
            \includegraphics[
                width=0.98\linewidth,
                trim=0 3in 10in 0,
                clip
            ]{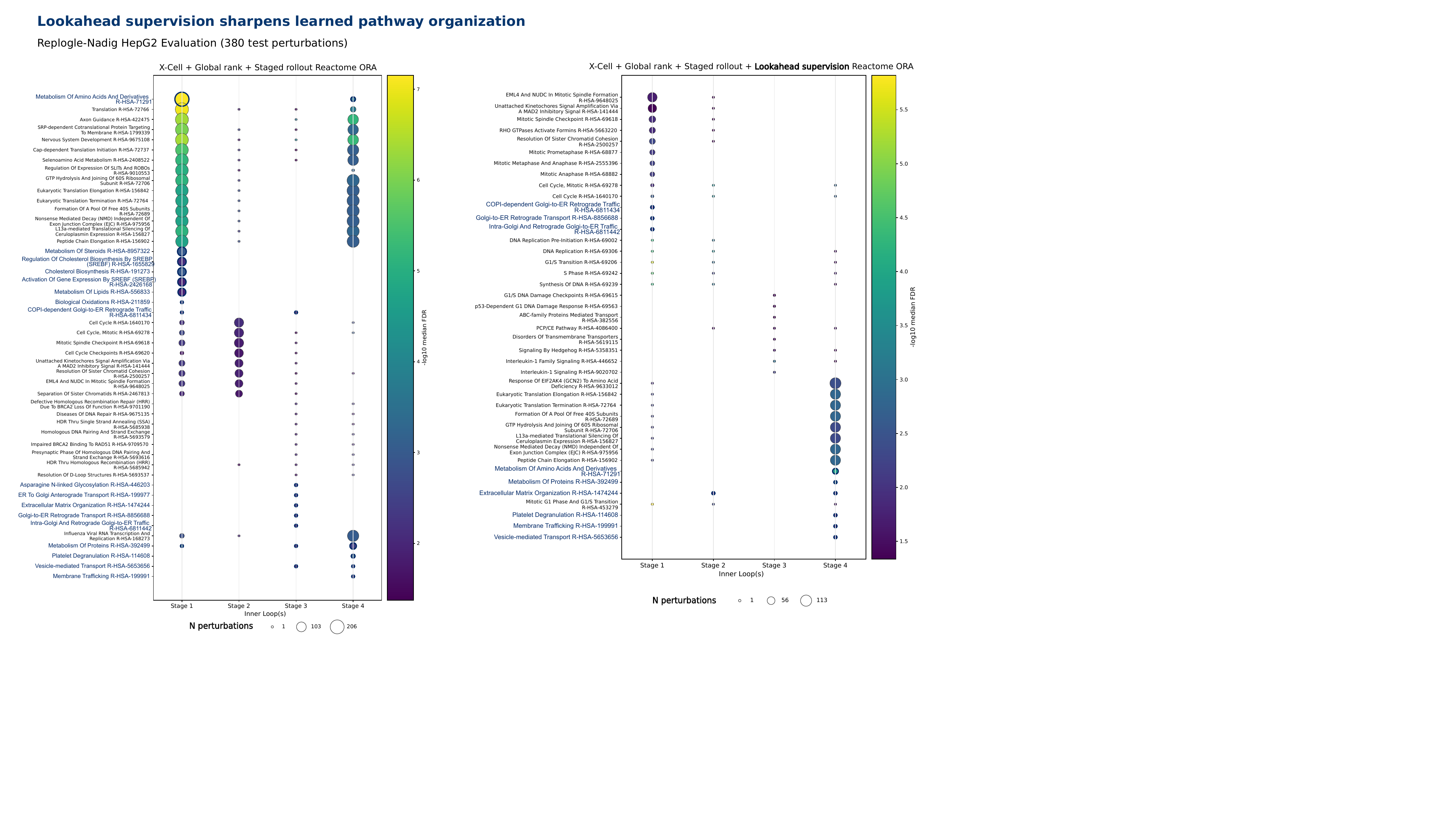}
        };
        \draw[white, line width=3pt] (img.south west) rectangle (img.north east);
    \end{tikzpicture}
    \caption{\textbf{Lookahead supervision sharpens learned pathway organization.}
Reactome over-representation analysis of top-ranked genes within learned inner-loop stages for Replogle-Nadig HepG2 held-out perturbations ($n=380$). The panels compare the global-rank + staged-rollout ablation with and without lookahead supervision, corresponding to rows in Table~\ref{tab:ablation}. Bubble size denotes the number of supporting perturbations, and color denotes $-\log_{10}$ median FDR. Blue labels and outlines mark curated HepG2-relevant terms.}
    \label{fig:supp_hepg2_lookahead_pathway_ablation}
\end{figure}

The two-pass Th17 pathway probe uses the cross-donor setting described in Appendix C.1.1. It evaluates an epoch-10 warm-started checkpoint with two outer loops, scorer-latent control-residual recurrence, default skip coefficient initialization, and no outer-loop normalization. Reactome enrichment is computed with the same top-ranked-gene and FDR convention described in Appendix~\ref{app:bio_extra}.

\clearpage
\begin{figure}[H]
    \centering
    \begin{tikzpicture}
        \node[inner sep=0pt] (img) {
            \includegraphics[
                width=0.95\linewidth,
                trim=0 2.5in 6in 0,
                clip
            ]{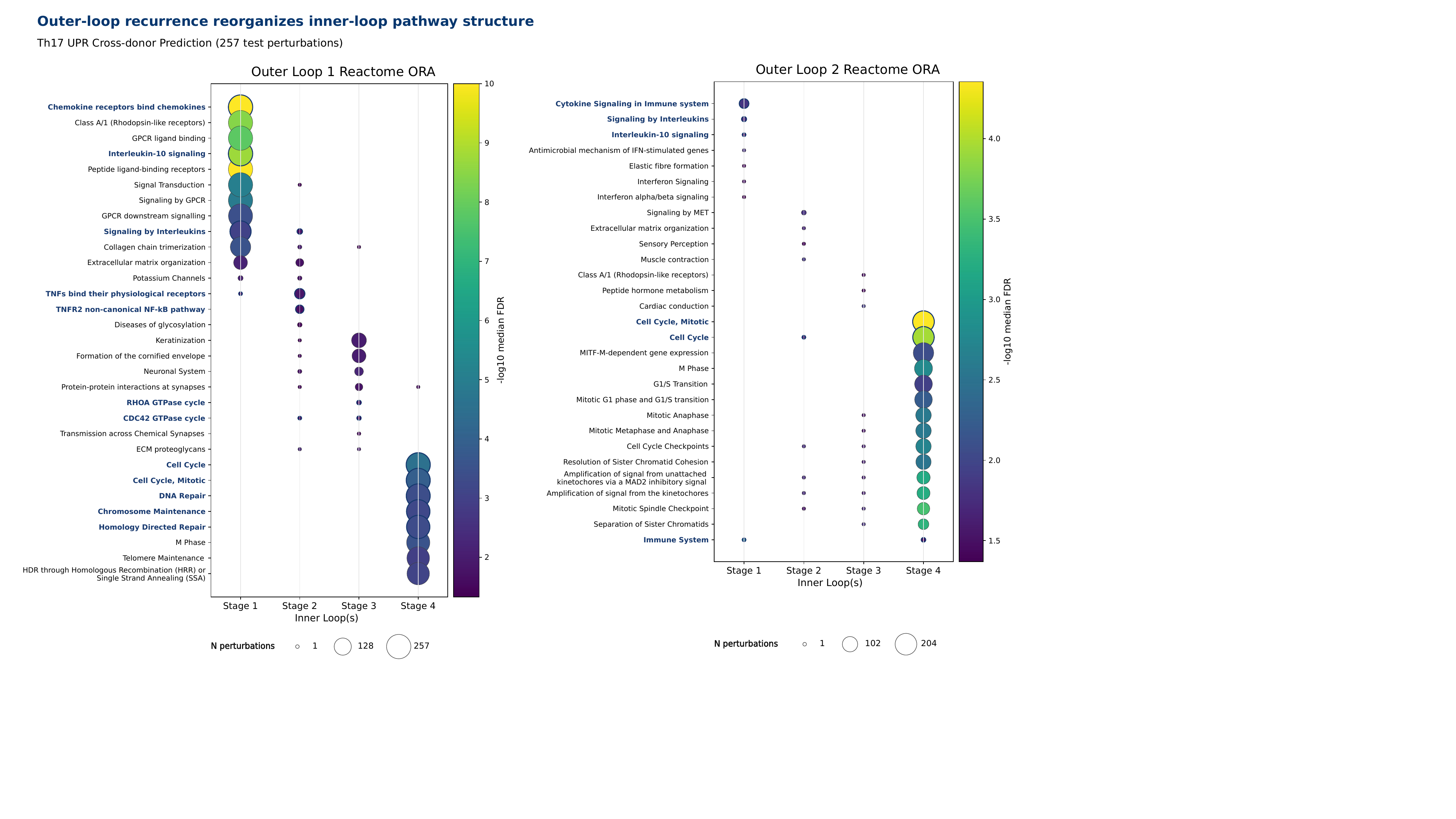}
        };
        \draw[white, line width=3pt] (img.south west) rectangle (img.north east);
    \end{tikzpicture}
    \caption{\textbf{Outer-loop recurrence reorganizes inner-loop pathway structure.}
    Reactome enrichment of top-ranked genes within each learned inner-loop stage for a two-outer-loop Th17 UPR cross-donor model. Panels show the first and second outer-loop passes. Bubble size denotes the number of held-out perturbations supporting each term, and color denotes $-\log_{10}$ median FDR. Although endpoint prediction does not substantially improve in this setting, the recurrent pass is not simply a duplicate of the first ordering. The first pass recovers broad pathway blocks, with chemokine/GPCR/interleukin programs enriched early, remodeling terms in intermediate stages, and broad cell-cycle/DNA-repair programs late. The second pass preserves this early-to-late organization while resolving more specific programs, including interferon-related terms early and mitotic G1/S transition, anaphase, spindle-checkpoint, and sister-chromatid programs late.}
    \label{fig:supp_th17_outer_loop_reactome}
\end{figure}

\clearpage
\begin{figure}[t]
    \centering
    \includegraphics[
        width=0.95\linewidth,
        trim=0 4in 0 0,
        clip
    ]{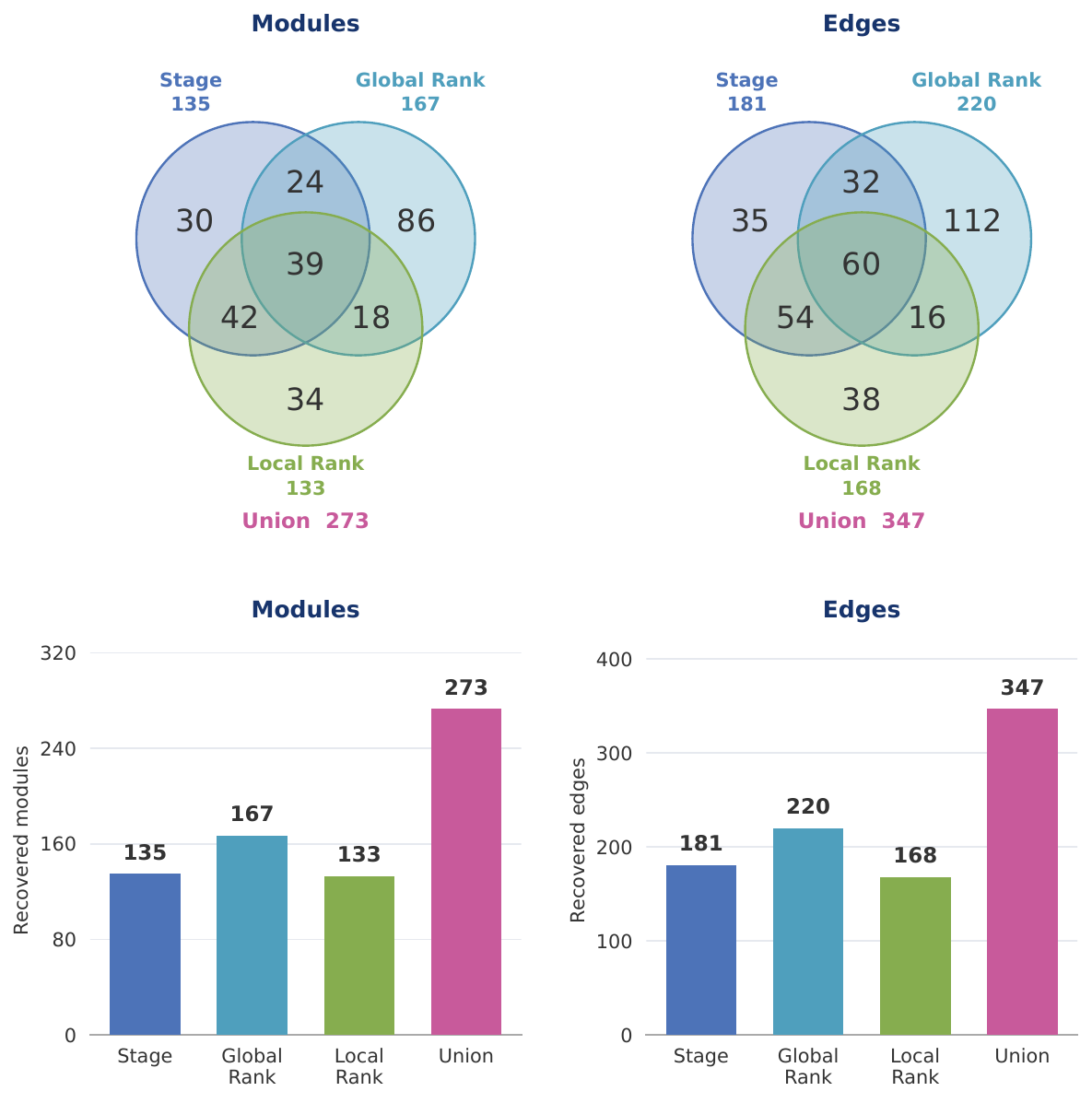}
    \caption{{
    \textbf{Overlap in CORUM recovery across the three rollout views.}
    For the Marson D2-to-D3 transfer at 8 hours of stimulation
    (6,997 perturbations), we clustered perturbations using stage,
    global-rank, or local-rank features.
    Venn diagrams show overlap in recovered gene-member modules (left)
    and same-complex target pairs (right).
    The three views collectively recover 273 unique modules and 347 pairs.
    Global rank recovers the most modules and pairs individually, while
    local rank contributes 34 additional modules and 38 additional pairs
    beyond the stage and global-rank views.
    Circle areas are schematic; region labels give exact counts.
    }}
    \label{fig:corum_view_overlap}
\end{figure}

\begin{figure*}[t]
    \centering
    \includegraphics[width=\textwidth]{
        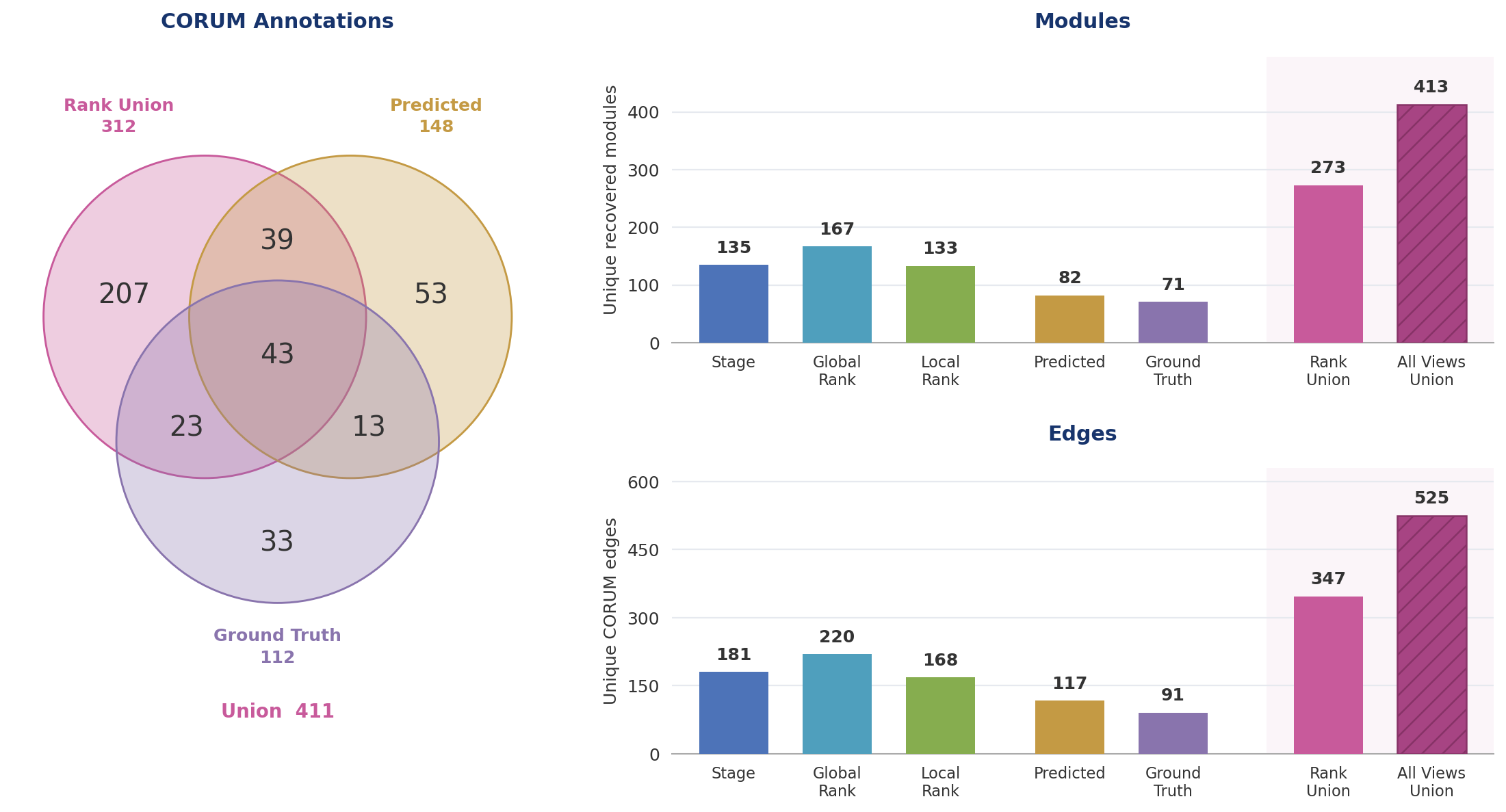
    }
    \caption{{
    \textbf{Overlap in CORUM recovery between rollout and expression views.}
    For the Marson D2-to-D3 transfer at 8 hours of stimulation
    (6,997 perturbations), we compared recovery from rollout ordering,
    predicted expression, and observed expression.
    The Venn diagram (left) shows overlap in distinct CORUM annotation names.
    Rank Union combines deduplicated recoveries across the three rollout
    views; Predicted and Ground Truth denote the corresponding expression views.
    Bar plots (right) show recovered gene-member modules (top) and
    same-complex target pairs (bottom), using the definitions in
    Figure~\ref{fig:corum_view_overlap}.
    All Views Union additionally includes both expression views.
    Circle areas are schematic; region labels give exact counts.
    }}
    \label{fig:corum_rollout_expression_overlap}
\end{figure*}

\end{document}